\newif\ifFSEshowdiff
\FSEshowdifffalse

\documentclass{article}

\AtBeginDocument{%
  }

\usepackage[preprint,nonatbib]{neurips_2025}
\makeatletter\renewcommand{\@noticestring}{Preprint.}\makeatother
\usepackage{cite}
\usepackage{amssymb}
\usepackage{hyperref}
\newcommand{\Description}[1]{}
\usepackage{amsmath}
\usepackage{graphicx}
\usepackage{textcomp}
\usepackage{multirow}
\usepackage{xspace}
\usepackage{hhline}
\usepackage[flushleft]{threeparttable}
\usepackage{tabularx}
\usepackage{array}
\usepackage{booktabs}
\usepackage[normalem]{ulem}

\usepackage{tikz}
\usepackage{xcolor}
\definecolor{citationblue}{HTML}{0055CC}
\definecolor{referenceblue}{HTML}{C23B22}
\definecolor{urlblue}{HTML}{006CB8}
\hypersetup{
  colorlinks=true,
  citecolor=citationblue,
  linkcolor=referenceblue,
  urlcolor=urlblue,
  citebordercolor={0 0.333 0.8},
  linkbordercolor={0.761 0.231 0.133},
  urlbordercolor={0 0.424 0.722}
}
\AtBeginDocument{\hypersetup{pdfborder={0 0 0.7}}}
\usepackage{url}
\usepackage{csquotes}
\usepackage{setspace}  
\newcommand*\circled[1]{\tikz[baseline=(char.base)]{
        \node[shape=circle,draw,fill=black, text=white,inner sep=0.5pt] (char) {\footnotesize #1};}}
\definecolor{myblue}{HTML}{4472C4}

\usepackage{tikz}
\usepackage{listings}
\usepackage{soul}

\makeatletter
\newenvironment{btHighlight}[1][]
{\begingroup\tikzset{bt@Highlight@par/.style={#1}}\begin{lrbox}{\@tempboxa}}
{\end{lrbox}\bt@HL@box[bt@Highlight@par]{\@tempboxa}\endgroup}

\newcommand\btHL[1][]{%
  \begin{btHighlight}[#1]\bgroup\aftergroup\bt@HL@endenv%
}
\def\bt@HL@endenv{%
  \end{btHighlight}%
  \egroup
}

\newcommand{\bt@HL@box}[2][]{%
  \tikz[#1]{%
    \pgfpathrectangle{\pgfpoint{1pt}{0pt}}{\pgfpoint{\wd #2}{\ht #2}}%
    \pgfusepath{use as bounding box}%
    \node[anchor=base west, fill=orange!30,outer sep=0pt,inner xsep=1pt, inner ysep=0pt, rounded corners=3pt, minimum height=\ht\strutbox+1pt,#1]{\raisebox{1pt}{\strut}\strut\usebox{#2}};
  }%
}
\makeatother

\definecolor{lightergray}{rgb}{0.85, 0.85, 0.85}
\definecolor{mylightblue}{RGB}{222, 235, 247}
\definecolor{mygray}{RGB}{237, 237, 237}

\definecolor{codegreen}{rgb}{0,0.6,0}
\definecolor{codegray}{rgb}{0.5,0.5,0.5}
\definecolor{codepurple}{rgb}{0.58,0,0.82}
\definecolor{backcolour}{rgb}{0.95,0.95,0.92}
\definecolor{alizarin}{rgb}{0.82, 0.1, 0.26}
\definecolor{azure(colorwheel)}{rgb}{0.0, 0.5, 1.0}
\definecolor{brandeisblue}{rgb}{0.0, 0.44, 1.0}
\definecolor{darktangerine}{rgb}{1.0, 0.66, 0.07}
\sethlcolor{codegreen}
\definecolor{mylightblue}{RGB}{222, 235, 247}
\definecolor{mygray}{RGB}{237, 237, 237}
\usepackage{colortbl}

\lstdefinestyle{mystyle}{
    language=[Sharp]C,
    basicstyle=\ttfamily\scriptsize\linespread{0.2}\selectfont,  
    backgroundcolor=\color{white},  
    commentstyle=\color{codegreen},
    keywordstyle=\color{magenta},
    numberstyle=\tiny\color{codegray},
    stringstyle=\color{codepurple},
    basicstyle=\ttfamily\scriptsize,
    breakatwhitespace=false,         
    breaklines=true,
    captionpos=b,
    frame=shadowbox,
    keepspaces=true,                 
    numbers=left, 
    numbersep=5pt,                  
    showspaces=false,                
    showstringspaces=false,
    showtabs=false,                  
    tabsize=2,
    moredelim=**[is][\btHL]{`}{`},
    moredelim=**[is][{\btHL[fill=green!30]}]{´}{´},
    moredelim=**[is][{\btHL[fill=red!30]}]{@}{@},
    breaklines=true       
}

\usepackage{algorithmic}
\usepackage{setspace}
\usepackage[ruled,linesnumbered,vlined]{algorithm2e}
\SetArgSty{textnormal}
\usepackage{enumitem}

\makeatletter
\DeclareRobustCommand\onedot{\futurelet\@let@token\@onedot}
\def\@onedot{\ifx\@let@token.\else.\null\fi\xspace}

\def\etc{\textit{etc}\onedot}

\makeatother

\usepackage[caption=false,font=footnotesize]{subfig}
\usepackage{graphicx}
\usepackage{lipsum}
\usepackage{mdframed}
\usepackage[skins]{tcolorbox} 
\tcbuselibrary{breakable} 
\newtcolorbox[auto counter, number within=section, list type=subsubsection, list inside=toc]{sectionbox}[1]{
colback=white, colframe=black, 
colbacktitle=white!80!gray, coltitle=black, 
fonttitle=\bfseries, title={Comment \thetcbcounter}, list entry={Comment \thetcbcounter\quad}, 
breakable, 
before upper={\parindent10pt\noindent},  
left = 1mm, 
    right = 1mm,
    top = 1mm,
    bottom = 1mm,
}

\newcommand{\answer}[2]{
\begin{tcolorbox}[breakable,width=\linewidth,boxrule=0pt,top=1pt, bottom=1pt, left=1pt,right=1pt, colback=gray!20,colframe=gray!20]
\textbf{Answer to RQ#1:} #2
\end{tcolorbox}
}

\newcommand\YAMLcolonstyle{\color{yamlOrange}\mdseries}
\newcommand\YAMLkeystyle{\color{black}\mdseries}
\newcommand\YAMLvaluestyle{\color{codegreen}\mdseries}
\definecolor{yamlOrange}{HTML}{A34D00}

\makeatletter

\newcommand\language@yaml{yaml}

\expandafter\expandafter\expandafter\lstdefinelanguage
\expandafter{\language@yaml}
{
  keywords={true,false,null,y,n},
  basicstyle=\ttfamily\mdseries\fontsize{7}{8.2}\selectfont,
  keywordstyle=\color{codegreen}\bfseries,                                
  sensitive=false,
  comment=[l]{\#},
  morecomment=[l]{\%},
  commentstyle=\color{purple},
  stringstyle=\YAMLvaluestyle,
  moredelim=[s][\color{yamlOrange}]{\&}{\ }, 
  moredelim=**[il][\YAMLcolonstyle{:}\YAMLvaluestyle]{:},   
  morestring=[b]',
  morestring=[b]",
  literate =    {---}{{\ProcessThreeDashes}}3
                {>}{{\textcolor{red}\textgreater}}1     
                {|}{{\textcolor{red}\textbar}}1 
                {\ -\ }{{\mdseries\ -\ }}3,
}

\lst@AddToHook{EveryLine}{\ifx\lst@language\language@yaml\YAMLkeystyle\fi}
\makeatother

\newcommand\ProcessThreeDashes{{\color{blue}\mdseries-{-}-}}

\RequirePackage{color}\definecolor{RED}{rgb}{1,0,0}\definecolor{BLUE}{rgb}{0,0,1} 
\DeclareOldFontCommand{\sf}{\normalfont\sffamily}{\mathsf} 
\ifFSEshowdiff
  \providecommand{\DIFadd}[1]{{\protect\color{blue} \sf #1}} 
  \providecommand{\DIFdel}[1]{{\protect\color{red} \scriptsize #1}} 
\else
  \providecommand{\DIFadd}[1]{#1} 
  \providecommand{\DIFdel}[1]{} 
\fi
\providecommand{\DIFaddbegin}{} 
\providecommand{\DIFaddend}{} 
\providecommand{\DIFdelbegin}{} 
\providecommand{\DIFdelend}{} 
\RequirePackage{listings} 
\RequirePackage{color} 
\lstdefinelanguage{DIFcode}{ 
  moredelim=[il][\color{red}\scriptsize]{\%DIF\ <\ }, 
  moredelim=[il][\color{blue}\sffamily]{\%DIF\ >\ } 
} 
\lstdefinestyle{DIFverbatimstyle}{ 
	language=DIFcode, 
	basicstyle=\ttfamily, 
	columns=fullflexible, 
	keepspaces=true 
} 
\lstnewenvironment{DIFverbatim}[1][]{\lstset{style=DIFverbatimstyle}}{} 
\lstnewenvironment{DIFverbatim*}[1][]{\lstset{style=DIFverbatimstyle,showspaces=true}}{} 
\title{VRAgent: Dependency-Guided Interaction Plan Generation and Execution for Automated VR Testing}
\author{
Jingwen Wu$^{1,\dagger}$ \quad Zhengyang Zhu$^{2,3,\dagger}$ \quad Hong-Ning Dai$^{1,*}$ \\
\textbf{Hanyang Guo$^{2}$ \quad Yuming Feng$^{4}$ \quad Zibin Zheng$^{2}$} \\[0.5em]
$^{1}$Department of Computer Science, Hong Kong Baptist University \\
$^{2}$School of Software Engineering, Sun Yat-sen University \\
$^{3}$Pengcheng Laboratory \\
$^{4}$Department of New Networks, Pengcheng Laboratory \\
\texttt{csjwwu@comp.hkbu.edu.hk}, \texttt{zhuzhy57@mail2.sysu.edu.cn} \\
\texttt{henrydai@comp.hkbu.edu.hk}, \texttt{guohy36@mail2.sysu.edu.cn} \\
\texttt{fengym@pcl.ac.cn}, \texttt{zhzibin@mail.sysu.edu.cn} \\
$^{\dagger}$Equal contribution (co-first authors)\quad $^{*}$Corresponding author
}
\newcommand{\AgentName}{\textsc{VRAgent}\xspace}
\begin{document}
\maketitle
\begin{abstract}
Despite the rapid proliferation of virtual reality (VR) applications, automated VR testing remains underexplored. Compared with traditional software, VR applications feature substantially larger exploration spaces and more diverse interaction modalities. However, existing VR testing tools suffer from poor coverage of interactions or require labor-intensive manual scene configurations.

We present \AgentName, an automated framework for dependency-guided interaction plan generation and execution in VR testing. \AgentName introduces the Test-Oriented Dependency Graph (TODG), a novel abstraction constructed by integrating Unity scene structural representation with C\# behavioral logic to capture cross-object interactions, relevant entities, program facts, and dependencies. Guided by TODG, an LLM-based planner generates hierarchical dependence-aware interaction plans that specify targets and actions. To resolve symbolic references, \AgentName designs a pipeline comprising Hierarchical Action Units (HAUs) and Adapted Action Units (AAUs) to bind runtime objects and execute the plans as Unity interactions.

We extensively evaluate \AgentName on 13 VR projects spanning diverse application domains across four LLM planner implementations, along with a comparison to state-of-the-art baselines (VRGuide and VRExplorer). The results show that \AgentName achieves the best test-plan quality and effectiveness, attaining an average method coverage of 90.4\% (evaluated via GPT-5), substantially outperforming VRGuide (60.6\%) and VRExplorer (84.4\%). A focused runtime study further shows that 82.3\% of planned actions execute successfully. Moreover, independent reference scenarios demonstrate the coverage and effectiveness of TODG-guided interaction plans. Finally, \AgentName exposes five real-world failures across four applications, including two undetected by the baselines. Collectively, these results demonstrate the effectiveness of dependency-guided interaction plan generation and execution for automated VR testing.

\end{abstract}

\section{Introduction}
\label{sec:Introduction}
Virtual reality (VR) provides an immersive, interactive experience to explore 3D scenes and control virtual objects using headsets and peripherals. Recent advances in VR technologies have led to the proliferation of VR applications (VR apps) across a wide range of domains, such as healthcare, education, training, architecture, and entertainment~\cite{prajapati2025virtual, elbadawy2025implementation,zekeik2025augmented}. According to a recent report~\cite{vrmarket}, the global VR market size is about \$44.4 billion in 2026 and is projected to reach around \$268.84 billion by 2035, accelerating at a CAGR of 22.23\%. 

Despite the rapid development of VR apps, automated testing for VR apps remains underexplored. Unlike traditional software testing, VR apps contain VR scenes involving vast 3D exploration spaces and diverse interaction modalities.  Early VR testing endeavors,  such as \textit{VRTest}~\cite{VRTest}, control the user's camera to explore and interact with virtual objects, but restrict interactions to pointer clicks, thereby limiting coverage. \textit{VRGuide}~\cite{VRGuide} improves exploration by applying the \textit{Cut Extension} technique, achieving higher object coverage than \textit{VRTest} with less time, but it only handles simple VR testing tasks and cannot interpret complex multi-step interactions. 
Recently, \textit{VRExplorer}~\cite{zhu_vrexplorer_ase25} further advances VR testing by leveraging the Entity-Action-Task (EAT) framework to model diverse interaction behaviors, navigate, and execute multiple types of actions. Despite having higher interaction coverage than \textit{VRGuide}, \textit{VRExplorer} heavily relies on manual scene analysis and interface configurations, thus limiting its scalability.  Nevertheless, these techniques still require substantial manual effort to identify relevant objects, configure actions, and define meaningful interaction sequences to test unseen projects. This gap motivates an urgent need for an \textit{automated VR testing method} to support diverse VR interactions while simultaneously achieving high coverage with minimal human effort.

Automating this process raises three challenges. First, evidence of VR interactions scatters across Unity scene hierarchies, components,
and event callbacks. It is necessary to recover the dependencies that link these artifacts to pinpoint objects participating in test-relevant interactions. Second, a feasible plan must leverage those dependencies to choose targets and compose interactions that span multiple objects. Treating objects in isolation fails to capture these coordinated behaviors. Third, plans describe targets and actions at a symbolic level, but execution requires concrete Unity objects, parameter values, and runtime instances. These symbolic references must be resolved and bound to actual runtime entities to execute interactions reliably.

To address these challenges, we present \AgentName, an automated framework for dependency-guided interaction plan generation and execution in VR testing. First, \AgentName constructs a Test-Oriented Dependency Graph (TODG) from Unity source code and scene artifacts. Specifically, Scene Structure Modeling captures entities, components, and structural relations, while Cross-Object Interaction Modeling identifies behavioral dependencies among objects. Together, these analyses produce a test-relevant graph for target selection and interaction plan generation. Next, \AgentName uses an LLM-based planner to traverse the relevant TODG subgraph and generate a hierarchical plan. Guided by TODG knowledge and a predefined action library, the planner specifies interaction targets, actions, parameters, and relevant dependencies. To preserve this structure for execution, Hierarchical Action Units (HAUs) represent the generated plan. Subsequently, Adapted Action Units (AAUs) resolve their symbolic references and bind them to Unity objects. Last, the execution engine performs the grounded actions in the application.

We evaluate our framework on 13 diverse types of VR open-source apps built on top of Unity\footnote{Unity dominates over 60\% of the market share for VR software development~\cite{unity}.}. 
These apps exhibit substantial scale and complexity, ranging from 989 to over 38K lines of code with hundreds to thousands of GOs. 
We also study four representative planner implementations. 
Next, we compare our \AgentName with two state-of-the-art VR testing approaches -- \textit{VRGuide} and \textit{VRExplorer} in terms of line-level and method-level coverage. A dependent reference scenario study and run-time execution analysis evaluate TODG coverage and interaction plan effectiveness with designed metrics.
This paper makes three contributions:
\begin{itemize}[leftmargin=*,labelindent=0pt,noitemsep,topsep=0pt]
    \item We introduce TODG, an artifact-derived abstraction that organizes test-relevant scene entities, program facts, structural relations, and cross-object interactions.
    \item We develop a dependency-guided pipeline that constructs hierarchical interaction plans and grounds their symbolic actions through reference resolution and runtime binding.
    \item We evaluate \AgentName on 13 projects against two baseline approaches. The evaluation covers TODG coverage, plan efficiency, and execution reliability. Our method facilitates efficient automated testing and achieves superior code coverage and method-level coverage.
\end{itemize}

\section{Background}
\subsection{Unity-Based VR Applications}
VR apps are typically built on top of general-purpose game engines to manage rendering, interaction, and execution logic. We focus on VR apps implemented by Unity, which is one of the most dominant development frameworks~\cite{Unity_market26}, integrated with almost all existing VR platforms, such as ARKit, ARCore, SteamVR, HoloLens, \etc.
In Unity, \textit{GameObjects} (GOs), \textit{Components}, and \textit{Prefabs} constitute the fundamental building blocks of a VR scene. 
A GO acts as a container that acquires behavior and properties through attached Components, such as renderers, colliders, and user-defined scripts. 
Among them, \texttt{\small MonoBehaviour}~\cite{Mono_doc} serves as the base class for most scripting components and defines the lifecycle and logic of its associated GO. 
By composing multiple reusable components, developers can construct complex interactive objects. 

\subsection{VR Testing}
Unlike traditional software testing, automated testing in VR apps involves multimodal interactions facilitated by various peripheral devices (i.e., shooting or grabbing objects via VR controllers) instead of simply clicking a button or touching/swiping a screen. Despite the recent advent of automated testing tools specifically developed for VR apps, SOTA solutions typically support only a limited range of interaction types or require substantial manual effort.
In this work, we tackle these challenges by first understanding the VR scene context and then leveraging this contextual information to perform consequent automated testing.

\begin{table}[htbp]
\centering

\caption{Unity Object Identifiers: Scope and Usage}

\label{tab:unity_ids}
\small
\setlength{\tabcolsep}{4pt}
\renewcommand{\arraystretch}{1.10}
\begin{tabularx}{\linewidth}{@{}>{\raggedright\arraybackslash}p{.18\linewidth}>{\raggedright\arraybackslash}p{.17\linewidth}>{\raggedright\arraybackslash}p{.27\linewidth}>{\raggedright\arraybackslash}X@{}}
\toprule
\textbf{ID Type} & \textbf{Timing} & \textbf{Persistence / Scope} & \textbf{Usage} \\
\midrule
\it Instance ID
& Runtime only
& Per session, unique in memory 
& Identify in-memory object instances \\

\it GUID 
& Authoring / Editor 
& Global across project 
& Reference assets in project \\

\it GlobalObjectID 
& Editor / Runtime 
& Global across prefabs/scenes/projects 
& Reference any object including scene objects \\

\textit{FileID} (Local ID) 
& Serialization 
& Per serialized file; change across sessions 
& Maintain object references in \texttt{.unity} or \texttt{.prefab} files \\
\bottomrule
\end{tabularx}
\end{table}

\textbf{Interaction Plan Generation and Execution.}
An \textit{interaction plan} hierarchically organizes VR interaction targets, actions, parameters, and relevant scene dependencies. After constructing TODGs, we use LLMs to generate these plans in a structured format and adapt them for execution in the corresponding projects. Execution requires concrete methods to locate target objects, bind interaction logic, and trigger event-driven behaviors within Unity's object model and runtime.

\textbf{Interaction Scenarios and Runtime Traces.}
A \textit{VR interaction scenario} is a finite, test-relevant behavior that starts from a defined application state, comprises agent actions and their causally triggered application events, and ends in an observable semantic outcome. We model a VR scenario as $S=\langle s_0,A,E,D,\phi\rangle$, where $s_0$ is the initial state, $A$ the actionable interactions, $E$ the internal events, $D$ their causal dependencies, and $\phi$ the expected postcondition. A \textit{reference scenario} is an evaluation specification constructed independently of \AgentName. A \textit{runtime trace} records the actions and events observed during plan execution, and a scenario completes only when its required interactions and events occur, and $\phi$ holds.

\textbf{Object Identification via Multiple IDs.} 
\label{subsec:Unity Object Identification via Multiple IDs}
Unity manages object references with several identifier systems. Each is tailored for a different scope, as summarized in Table~\ref{tab:unity_ids}. Herein, \textit{Instance IDs} uniquely identify objects in memory at runtime. They are lost when the session ends. \textit{GUIDs} provide stable identifiers for assets during development, but they cannot be accessed by the player. \textit{GlobalObjectID} unifies asset GUIDs with local identifiers to reference assets, scene objects, and prefab instances across the editor. However, their resolution still depends on the editor side. Finally, \textit{FileIDs} maintain internal links within scene files but are not globally unique.
As no single system solves all identification needs, developers need to carefully manage how these different IDs interact.

\textbf{Events Binding System.} 
Unity uses \texttt{\small event} for decoupled communication, working at language and engine levels. 
At the language level, events are built upon C\# \texttt{\small delegate} and \texttt{\small event}, offering type-safe, compile-time bindings but requiring explicit code configuration. 
At the engine level, Unity’s serializable \texttt{\small UnityEvent} can be flexibly configured in the editor without code. 
Internally, \texttt{\small UnityEvent} supports both \textit{persistent calls} and \textit{runtime calls}. 
To connect editor settings to runtime code, Unity uses C\# reflection to resolve and invoke the correct methods.
The dual approach combines compile-time safety with runtime flexibility and editor-based configuration.

\section{Test-Oriented Application Modeling and Interaction Plan Generation}

\begin{figure}[!hbp]
    \centering

    \includegraphics[width=1\linewidth]{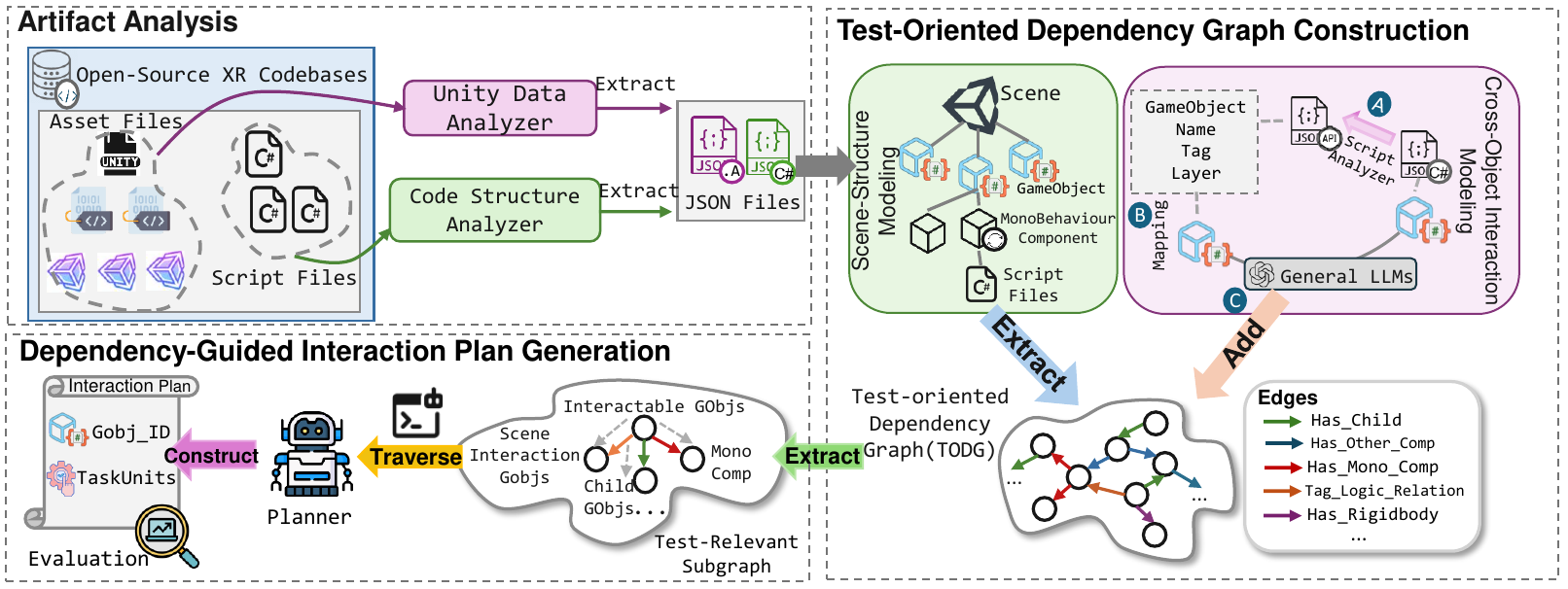}
    \caption{Application Modeling and dependency-guided interaction plan generation.}
    \Description{Unity scene and source artifacts are analyzed to build TODG, from which relevant objects and relations are supplied to the planner through graph traversal.}
    \label{fig:planning_overview}

\end{figure}

Fig.~\ref{fig:planning_overview} elaborates on how \AgentName derives interaction plans from application artifacts. The upper path collects Unity scenes and scripts to extract structured relations and program call analysis. Scene Structure Modeling (SSM) and Cross-Object Interaction Modeling (COIM) consolidate these facts into TODG, an operational model of scene and program knowledge. Along the lower path, TODG identifies test targets and supplies their relevant dependency nodes to the planner, which constructs an interaction plan with multi-object tasks and action sequences.

\subsection{Artifact Analysis}
We first construct open-source VR codebases. To evaluate the effectiveness of the proposed framework against SOTA testers, we include \DIFdelbegin \DIFdel{those projects in }\DIFdelend \DIFaddbegin \DIFadd{projects used by }\DIFaddend \textit{VRGuide} and \textit{VRExplorer}. We further expand to other open-source VR projects collected from GitHub. To extract useful information from Unity scenes, we then customize UnityLint (a SOTA SAT)~\cite{10174134}. UnityLint utilizes the Roslyn compiler~\cite{roslyn} and its API to process scripts ( C\# files attached to GOs to define app logic) and asset files (e.g., \texttt{\footnotesize.3ds}, \texttt{\footnotesize{.fbx}}, \texttt{\footnotesize.shader}, \texttt{\footnotesize{.mat}}, and \texttt{\footnotesize.unity}), generating extracted facts stored in JSON files. UnityLint also enables queries on these JSON files to locate specific variables or methods. In our study, we tailor UnityLint's \textit{Unity Data Analyzer} to analyze asset files and \textit{Code Structure Analyzer} to parse C\# source code and produce JSON files containing information on apps' scenes and game logic used to build TODGs.

\subsection{Test-Oriented Dependency Graph Construction}
\label{depend}

We construct TODG in two complementary stages. Scene Structure Modeling (SSM) models scene entities and structural relations from the extracted facts. Cross-Object Interaction Modeling (COIM) then analyzes Unity APIs and program conditions for evidence that one object can locate, create, constrain, or affect another. Together, these stages retain artifact-derived knowledge for identifying interaction participants, inferring prerequisites, constructing multi-object interactions, and resolving objects during execution.

\subsubsection{Scene Structure Modeling} 

\begin{figure}[tbp]
    \centering

    \includegraphics[width=.78\linewidth]{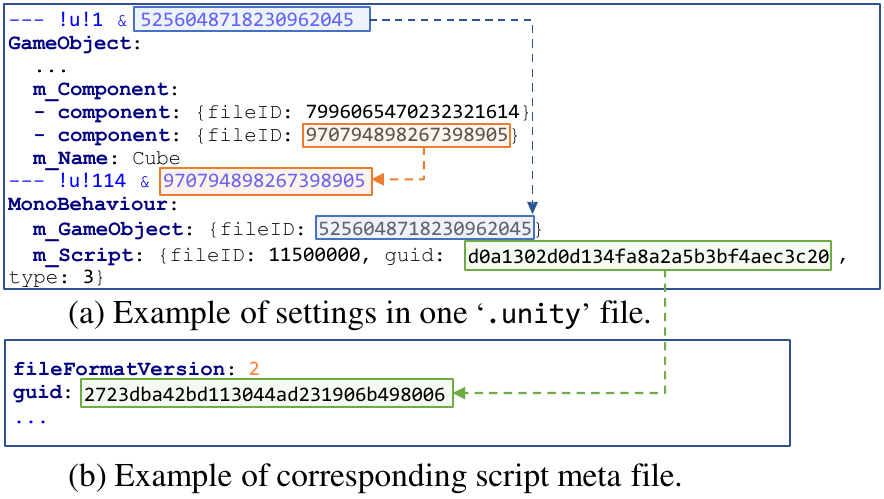}
    \caption{Scene and script artifacts in \texttt{escapeVr}.}
    \Description{An example Unity scene-file fragment and its associated script metadata used to recover GameObjects, components, and source-code links.}
    \label{fig:code_1}

\end{figure}

Given the extracted JSON files from Data Collection, we automatically construct associations among Scenes, GOs, and their respective Components. First, we identify the specific scene files used in the app by parsing the project's \texttt{\footnotesize EditorBuildSettings} asset file. Then, for each identified scene, we extract all GOs and their attached components from the corresponding \texttt{\small .unity} file. Fig.~\ref{fig:code_1}(a) illustrates a scene fragment that records a GO, its FileID, and its attached components. Fig.~\ref{fig:code_1}(b) shows the corresponding metadata, whose GUID links a MonoBehaviour component to its source script. We next extract dependencies between GOs and their components (i.e., Transform, Rigidbody, Collider, and MonoBehaviour). A MonoBehaviour component is further connected to its
corresponding script through the GUID stored in the component's
\texttt{\small m\_Script} property. The association allows the
TODG to connect a GO with the script that implements its event-handling
logic. In particular, Rigidbody and Collider components provide structural
evidence for physics-related events, such as collision and trigger
callbacks, while MonoBehaviour scripts contain the logic executed in
response to these events. Additionally, the dependencies of composite GOs can be inferred from the `\texttt{\small m\_Children}' property of their attached Transform components. We further detect each child's attached components and add additional edge types to represent their dependencies. Through this stage, we map GO's corresponding components to Parent-child relations.

\begin{figure}[htbp]
\centering
    \includegraphics[width=.91\linewidth]{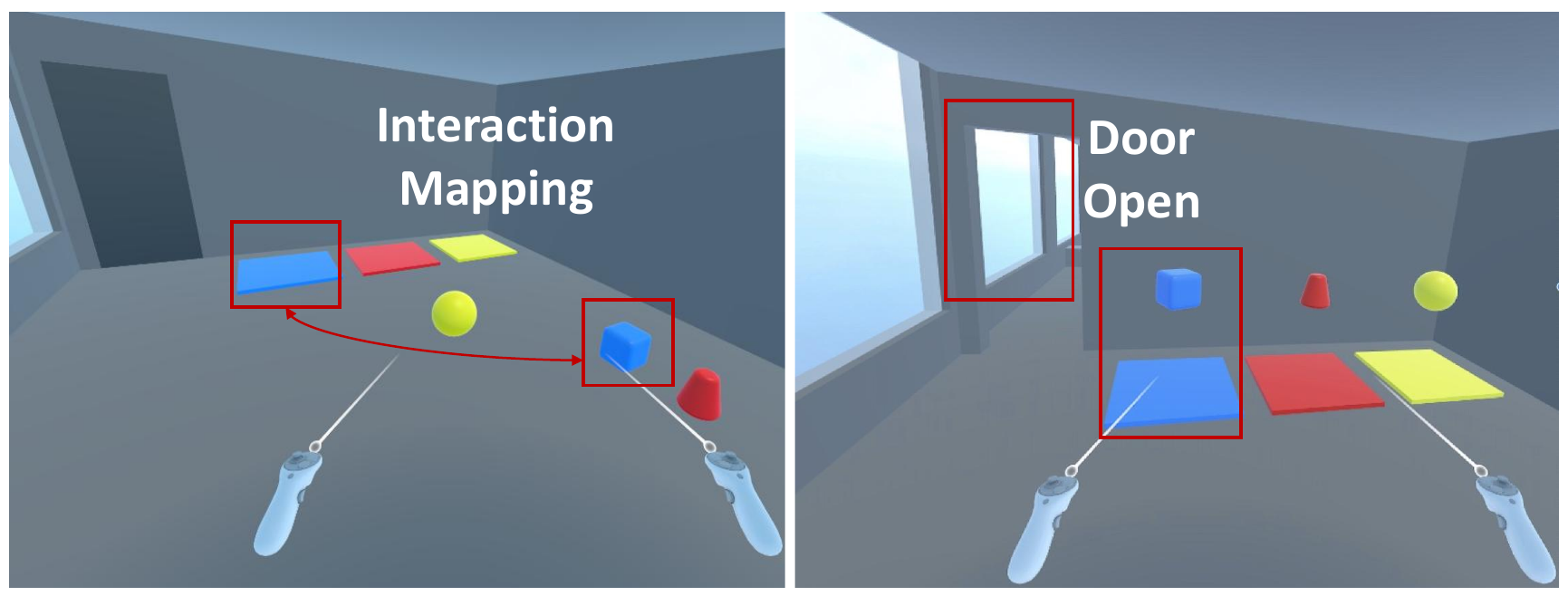}
\caption{Examples of interactions in project \texttt{escapeVr}.}
\label{fig:escapevr}
\centering

\end{figure}

\begin{figure}[tbp]
\centering
    \includegraphics[width=1\linewidth]{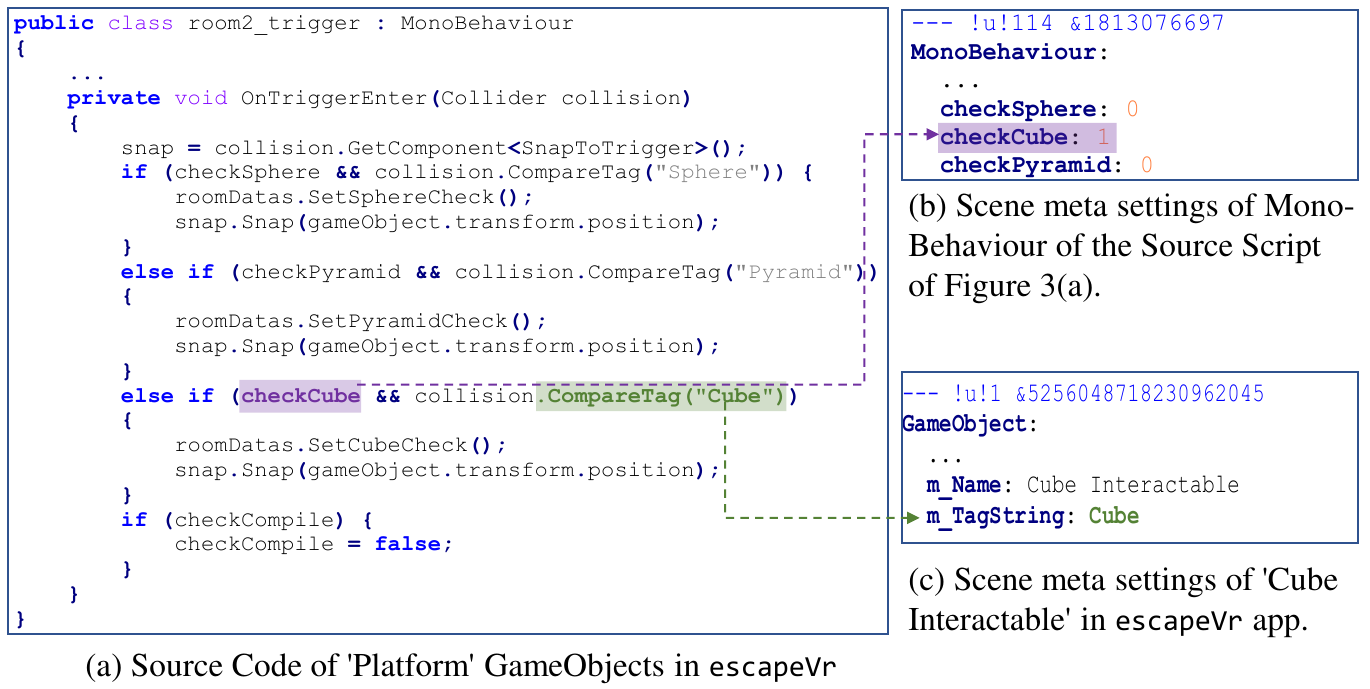}
\caption{Examples of \texttt{escapeVr} source code.}
\label{fig:code}
\centering
\end{figure}

\subsubsection{Cross-Object Interaction Modeling}
\label{cross_object_modeling}
Advanced techniques are required to detect \textit{cross-object interactions} (COIs) spanning multiple GOs. Identifying such events provides sufficient information for triggering sequential actions across multiple GOs. In Unity practice, two types of functions are typically used to invoke COIs. 
The first interaction involves \texttt{\small Instantiate} and \texttt{\small Destroy} in Scripting APIs. We map the spawned \texttt{\small GO} parameter with the target script's attached object. The distinction is important for testing because spawned objects do not exist until their instantiation events are triggered. Conversely, an object cannot be tested, once destroyed.

The second interaction involves retrieving GOs using Unity APIs. In 3D scenes, events are often triggered by GO collisions or interactions. Unity provides APIs to locate specific GOs in a scene by name, tag, or layer.  One typical interaction for our example project, \texttt{\small escapeVr}, is shown in Fig.~\ref{fig:escapevr}. In this scene, players must place GOs onto their corresponding platforms to open the door. Correct matches cause the GO to float above the platform. Once all three platforms are matched, the door opens.
 Fig.~\ref{fig:code}(a) presents the source code attached to ``Platform'' in \texttt{\small escapeVr}. Fig.~\ref{fig:code}(b) shows the MonoBehaviour settings for the blue platform.
The property \texttt{\small checkCube} is set to true. According to the `if' statement in the source code, this setting requires the blue platform to detect GOs with the `Cube' tag using \texttt{\small .CompareTag("Cube")}. As shown in Fig.~\ref{fig:code}(c), a GO named `Cube Interactable' is assigned the tag `Cube' through the \texttt{\small m\_TagString} property. 
Therefore, `Cube Interactable' can be associated with the blue platform, enabling COIs between them. Table~\ref{tab:logic} summarizes the Unity APIs associated with special GO interaction events. To locate these APIs, we customize UnityLint’s \textit{Code Smell Analyzer} as our \textit{ScriptAnalyzer} by developing custom rules that query the JSON files generated by the \textit{Code Structure Analyzer}. 
Specifically, we first retrieve all invocations containing APIs stated in Table~\ref{tab:logic}, and then filter these invocations according to common usage recommended in Unity’s official documentation.

\begin{table}[htbp]
\caption{Information of COIs in Unity.}

\label{tab:logic}
\centering
\small
\setlength{\tabcolsep}{6pt}
\renewcommand{\arraystretch}{1.04}

    \begin{tabular}{@{}ll@{}}
\toprule
\textbf{Interaction Logic} & 
\textbf{APIs} 
\\\midrule
\multirow{2}{*}{\small Instantiate/Destroy GameObjects} & \texttt{\small Instantiate()} \\
& \texttt{\small Destroy()} \\ 

\midrule
\multirow{3}{*}{\small Retrieve GameObjects with Names} & \texttt{\small Transform.Find()} \\
 & \texttt{\small Transform.GetChild()} \\
 & \texttt{\small GameObject.Find()} \\ \midrule
 \multirow{3}{*}{\small Retrieve GameObjects with Tags} & \texttt{\small GameObject.CompareTag()} \\
 & \texttt{\small GameObject.FindWithTag()} \\
 & \texttt{\small GameObject.FindGameObjectsWithTag()} \\ \midrule
\small Retrieve GameObjects with Layers & \texttt{\small LayerMask.LayerToName()} \\
\bottomrule
\end{tabular}
\end{table}

To predict COIs, we apply rule-based SATs to analyze correlations through interprocedural and conditional gating mechanisms across both asset and script files. 
Specifically, we use COIs in \texttt{\small escapeVr} to illustrate the process. First, each GO is assigned its tag via the \texttt{\small m\_TagString} property. Then, we aggregate the conditions, establishing correlations between the source code for matching APIs and the GO-extracted JSON meta settings. Finally, we output the FileID list of all related GOs and add edges to TODG between GOs that have COIs. In this stage, we map events and interactions between GOs.

\subsubsection{Test-Oriented Dependency Graph} The two analyses produce a directed graph $\mathcal{G} = \{\mathcal{V}, \mathcal{E}\}$. Nodes $\mathcal{V}$ represent GOs, attached components (e.g., Transform, Rigidbody, Collider, and MonoBehaviour), and script files. Edges $\mathcal{E}$ record structural relations or behavioral evidence relevant to target selection and interaction plan generation. The resulting graph connects test targets to application entities, prerequisites, and cross-object relations derived from project artifacts.
Table~\ref{tab:todg} summarizes the retained node and edge types and identifies the modeling stage that produces each relation. For example, ($\mathcal{V}_\text{GO1}$, $\mathcal{E}_\text{Has\_Child}$, $\mathcal{V}_\text{GO2}$) records scene structure, whereas a COI edge provides evidence that two objects participate in related behavior. SSM contributes knowledge about object organization and executable components, while COIM contributes knowledge about cross-object prerequisites and effects. The resulting graph supports target discovery, informs the generation of multi-object interaction plans, and provides identifiers for downstream object binding.

\begin{table}[tbp]
\caption{Node and Edge Types in TODG.}
\label{tab:todg}
\centering
\small
\setlength{\tabcolsep}{2.5pt}
\renewcommand{\arraystretch}{1.08}
\begin{tabularx}{.94\linewidth}{@{}>{\raggedright\arraybackslash}p{.26\linewidth}l l >{\raggedright\arraybackslash}X@{}}
\toprule
\textbf{(Source Node, Target Node) } & \textbf{Edge Type ($\mathcal{E}$)} & \textbf{Stage} & \textbf{Description} \\
\midrule
(GameObject, GameObject)  & \cellcolor{mylightblue}{Has\_Child} & \cellcolor{mylightblue}{SSM} & \cellcolor{mylightblue}{Parent-child relationship.} \\
 &  \cellcolor{mygray}{Tag\_Logic\_Relation} & \cellcolor{mygray}{COIM} &  \cellcolor{mygray}{COI logic of finding matching `Tag'.} \\
 &  \cellcolor{mygray}{Gobj\_Find\_Logic\_Relation} & \cellcolor{mygray}{COIM} & \cellcolor{mygray}{COI logic for finding Gobj.} \\
 &  \cellcolor{mygray}{Layer\_Logic\_Relation} & \cellcolor{mygray}{COIM} & \cellcolor{mygray}{COI logic of finding matching `Layer'.} \\
(GameObject, Transform) & \cellcolor{mylightblue}{Has\_Other\_Comp} & \cellcolor{mylightblue}{SSM} & \cellcolor{mylightblue}{Gobj has a Transform component.} \\
(GameObject, MonoBehaviour) & \cellcolor{mylightblue}{Has\_Mono\_Comp} & \cellcolor{mylightblue}{SSM} & \cellcolor{mylightblue}{Gobj has a MonoBehaviour component.} \\
(GameObject, Collider) & \cellcolor{mylightblue}{Has\_Collider} & \cellcolor{mylightblue}{SSM} & \cellcolor{mylightblue}{Gobj has a Collider component.} \\
(GameObject, Rigidbody) & \cellcolor{mylightblue}{Has\_Rigidbody} & \cellcolor{mylightblue}{SSM} & \cellcolor{mylightblue}{Gobj has a Rigidbody component.} \\
(MonoBehaviour, Script\_file) & \cellcolor{mylightblue}{Source\_Code\_File} & \cellcolor{mylightblue}{SSM} & \cellcolor{mylightblue}{Script with MonoBehaviour component.} \\
(MonoBehaviour, GameObject) & \cellcolor{mygray}{Instantiate\_Logic\_Relation} & \cellcolor{mygray}{COIM} & \cellcolor{mygray}{Special logic for instantiating Gobj.} \\
\bottomrule
\end{tabularx}
\end{table}

\subsection{Dependency-Guided Interaction Plan Generation}

Many scene objects provide only geometry or decoration. We retain GOs with outgoing edges of ``Has\_Mono\_Comp'' and the relations needed to interpret their behavior; we call the result the \textit{test-relevant TODG subgraph}. Its objects become candidate interaction targets, while its structural and COI edges encode cues about compatible objects, prerequisites, and potential effects. Interaction plan generation operationalizes a reasoning pattern used by an informed tester: select a target behavior, inspect the objects involved, follow the relations that reveal its prerequisites, and compose compatible actions into an executable sequence. Our current planner performs this procedure through depth-first traversal and incremental plan expansion. We evaluate GPT-5, GPT-5.2, Gemini-3-Pro, and Qwen3-Max as interchangeable planner implementations; the modeled knowledge and the remaining execution pipeline are independent of the selected model.

\textit{1) Plan-Generation Constraints and Examples:}
Interaction plan generation begins with a specification that defines the test target, the output structure, the supported actions, and the redundancy constraints. For each target GO, \AgentName assembles context from the application and scene names, the GO's scene metadata, and the source code of its attached scripts. It also provides an example illustrating the required hierarchy of tasks and actions. Together, these inputs specify the behavior to exercise and the structure of the resulting plan.

The specification contains two complementary constraints. \textit{AU Guidelines} define the available Action Units, their parameters, and their HAU representation (\S~\ref{subsubsec: Data Structure: Hierarchical Action Units}). The \textit{Duplication Policy} (DP) prevents an explicit \textit{Trigger} action when another action already invokes the same method or event. Consequently, the planner operates within an execution-compatible action vocabulary while avoiding redundant interactions.

\textit{2) Dependency-Guided Interaction Plan Generation:}
Starting from a target GO, \AgentName performs a depth-first traversal of its test-relevant TODG subgraph. At each visited node, it extends the construction context with the node's program facts and its structural or COI relation to previously visited objects. Parent--child relations preserve the scene hierarchy, whereas COI edges introduce the related objects and conditions needed to exercise cross-object behavior. For example, a \texttt{\small CompareTag()} relation contributes the matching target GO and the condition under which the interaction becomes feasible. This procedure continues until every node relevant to the target has been processed.

To maintain dependency context across related objects, \AgentName uses a bounded construction history containing the plan-generation specification, target context, prior requests, and previously produced plan fragments. The parameter \texttt{maxTurns} limits this local history; when the limit is reached, \AgentName starts a new segment while retaining the target and current dependency context. Each segment therefore remains focused, while the accumulated hierarchy represents the multi-object interaction sequence. The output is a hierarchical plan whose tasks follow the selected targets and whose actions reflect TODG dependencies and predefined action constraints. Our implementation realizes this planner through a structured conversation with an LLM, but the construction procedure is defined by TODG traversal, context assembly, and the plan specification rather than by a particular model.

\newcommand{\altinstruct}{AltInstruct\xspace}

\section{Plan-to-Execution Pipeline}
\subsection{Interaction Plan Adaptation}

Interaction plans specify symbolic targets and actions, but Unity requires concrete object references, component instances, methods, and serialized parameters. Moreover, these references are not stable by default: identifiers can differ across scene files, prefab instances, editor sessions, and runtime objects. Therefore, \AgentName introduces an explicit adaptation stage rather than interpreting the plan JSON directly.

\begin{table}[!hbp]
\centering
\caption{Abstraction levels from plans to execution.}
\label{tab:dataflow_abstraction}

\small
\setlength{\tabcolsep}{8pt}
\renewcommand{\arraystretch}{1.10}
\begin{tabular}{@{}lcl@{}}
\toprule
\textbf{Abs. Level} & \textbf{Data Representation} & \textbf{Applicable Domain / Scope} \\
\midrule
\textbf{High-Level} 
& HAUs
& Cross-Platform, -Engine, and -Language  \\
\midrule

\textbf{Mid-Level} 
& AAUs 
& Cross-platform, C\#-oriented\\
\midrule
\textbf{Low-Level} 
& Actions 
& Unity-VR-specific \\
\bottomrule
\end{tabular}

\end{table}

\begin{figure}[tbp]
    \centering

    \includegraphics[width=1\linewidth]{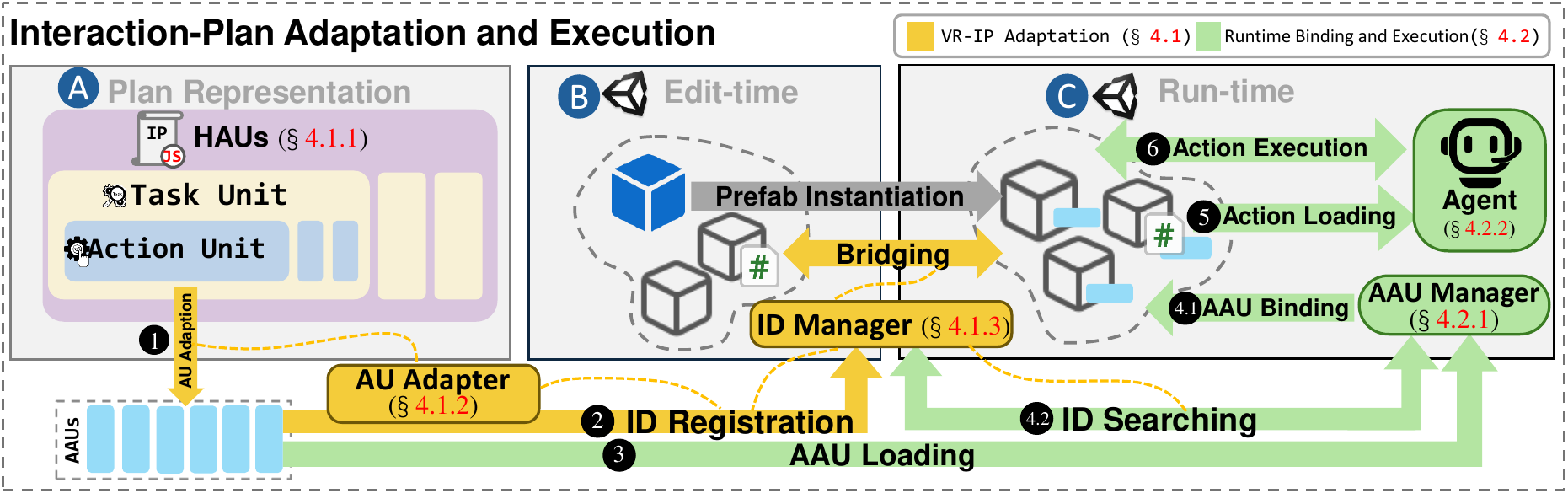}
    \caption{Interaction plan adaptation and execution in \AgentName.}
    \Description{The pipeline transforms a hierarchical plan into Unity-oriented actions, registers object identifiers, binds runtime instances, and executes the resulting interactions.}
    \label{fig:adaptation_overview}

\end{figure}

Fig.~\ref{fig:adaptation_overview} describes this process. Panel A stores each interaction plan as a hierarchy of tasks and actions. Panel B performs edit-time specialization and identifier registration, including the prefab bridge needed to preserve object identity. Panel C then searches runtime objects, binds AAUs, loads their actions, and executes them. Within this flow, a Hierarchical Action Unit (HAU) preserves the plan's targets, actions, and hierarchy without embedding runtime objects; the AU Adapter specializes it into a Unity/C\#-oriented Adapted Action Unit (AAU); and the ID Manager resolves references across editor and runtime contexts. Table~\ref{tab:dataflow_abstraction} distinguishes these abstraction levels: plans and HAUs express test actions, AAUs encode engine-facing operations, and runtime actions operate on concrete scene objects.

\subsubsection{Hierarchical Plan Representation}

\label{subsubsec: Data Structure: Hierarchical Action Units}

\begin{figure}[tbp]
    \centering

    \includegraphics[width=.80\linewidth]{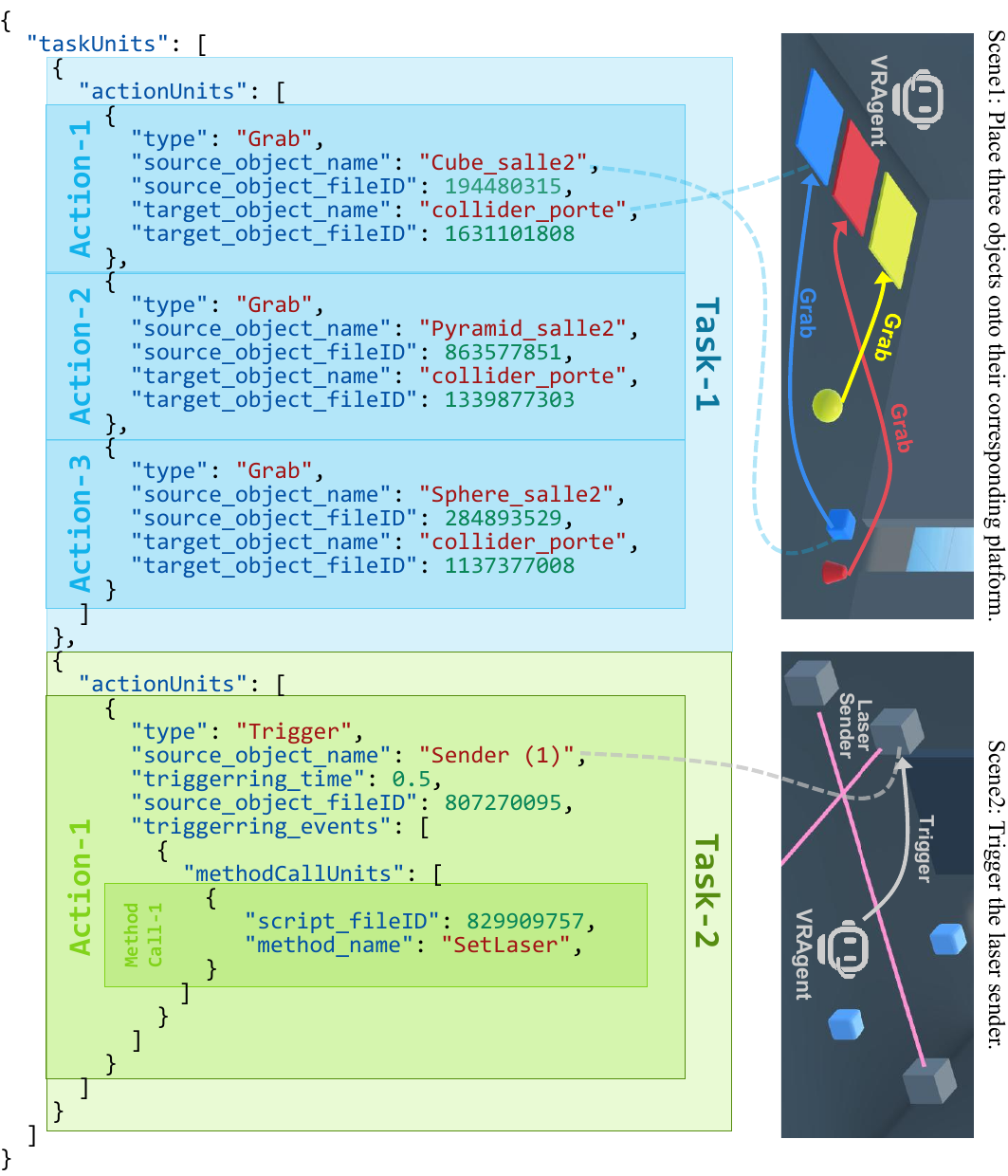}
    \caption{Example of an HAU-based interaction plan in \texttt{escapeVr}.
    }
    \label{fig:hau_example}

\end{figure}

An HAU defines the contract between interaction plan generation and execution. For one scene, a root \texttt{\small TaskList} contains a sequence of \texttt{\small Task Units}; each task contains actions such as grab, trigger, transform, or move. An action records its symbolic targets and may include \texttt{\small EventUnits} for sequential or parallel callbacks. This hierarchy preserves multi-step interactions while deferring Unity-specific binding to the adaptation stage. In addition, new actions can be added without changing the task structure. Fig.~\ref{fig:hau_example} shows a plan for \texttt{escapeVr}: one task places three objects on their designated platforms, and another activates the resulting behavior.

\subsubsection{Action Specialization and Reference Registration}
\label{subsubsec:AU Adapter}

The AU Adapter transforms each HAU action into a C\#-oriented Adapted Action Unit (AAU). An AAU is Unity-compatible yet independent of any particular runtime instance, as summarized in Table~\ref{tab:dataflow_abstraction}.

Performing entirely at \textit{Unity edit-time}, the adaptation has two responsibilities: \circled{\footnotesize 1}~\textbf{AU Adaptation}. Each \texttt{\small AU} defined in HAUs is deserialized and mapped to its corresponding \textit{C\# data class} using polymorphism. The process materializes a C\#-oriented representation of the action, including its type, static parameters, referenced FileIDs, and serialized event descriptions. At this stage, the adaptation focuses exclusively on structural and semantic specialization, without resolving concrete Unity object references or invoking runtime behaviors. \circled{\footnotesize 2}~\textbf{ID Registration.} All FileIDs referenced by the resulting AAUs, including those corresponding to scene objects, prefab instances, and scripts, are registered with ID Manager. The registration establishes a persistent, editor-time association between abstract IDs and scene-level entities, forming the basis for consistent object resolution during runtime execution.

AU~Adapter~is~implemented~via~an~\texttt{\footnotesize ActionUnitConverter} built on~\texttt{\footnotesize Newtonsoft.Json}~\cite{Newtonsoft_JSON}. The converter inspects the \texttt{\small type} field of each HAU's action and instantiates the corresponding C\# subclass, enabling extensibility to newly introduced action types without modifying the adapter logic. Event-related information specified in HAUs is translated into serialized \texttt{\small EventUnit} and \texttt{\small methodCallUnit} objects. These objects capture invocation intent (e.g., target script identifiers and method names), but intentionally defer method binding and object resolution. Such bindings are completed later by the AAU Manager during runtime execution. By separating {AU Adaptation} from {ID Registration}, the AU Adapter cleanly decouples {structural specialization} from {identifier management}. Together, these two steps enable a controlled descent from abstract, engine-agnostic HAUs to Unity-oriented AAUs.

\subsubsection{ID Manager}

\label{subsubsec:ID Manager}
\begin{figure}[tbp]
    \centering

    \includegraphics[width=.85\linewidth]{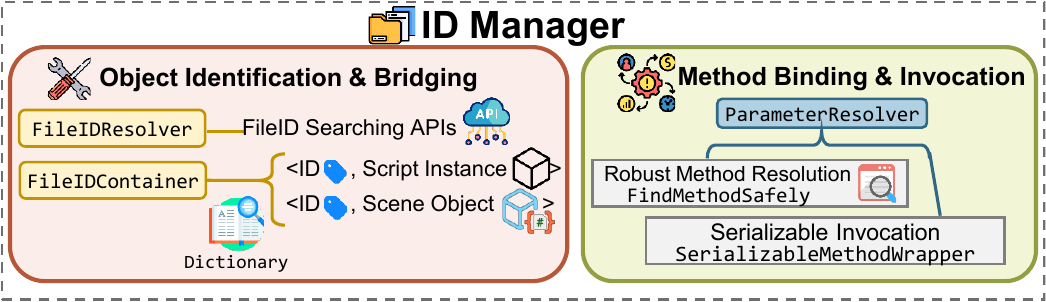}
    \caption{Architecture of ID Manager.
    }
    \label{fig:ID Manager}
\end{figure}

The ID Manager maps static, text-based interaction plans to dynamic Unity runtime objects through three components: \texttt{\small FileIDResolver} (FIDR), \texttt{\small FileIDContainer} (FIDC), and \texttt{\small ParameterResolver}, as shown in Fig.~\ref{fig:ID Manager}.

\textit{Object Identification and Bridging.}
To bridge the gap between JSON-based identifiers and Unity scenes, we implement FIDR and FIDC as lightweight \texttt{\small MonoBehaviour} components~\cite{Mono_doc}.
During plan import, FIDR parses the JSON representation, resolves referenced objects, and registers them for lookup. It employs specialized search algorithms to ensure efficient retrieval across complex scene hierarchies and nested prefabs.
Completing object resolution, FIDC is instantiated as a singleton root \texttt{\small GO}, which serves as the central runtime registry, maintaining two distinct dictionaries:
(i) \texttt{\small <ID, Scene Object>} for tracking GOs and prefab instances, and
(ii) \texttt{\small <ID, Script Instance>} for specific components attached to those objects.
The decoupled design ensures stable object references, remaining robust despite shifted internal prefab FileIDs between editor sessions or instantiation contexts.

\textit{Method Binding and Invocation.}
We implement \texttt{\small ParameterResolver} to extend identification from the object level to method-level binding. Its design resolves two primary execution challenges: i) \textit{Robust Method Resolution:} To address unreliable reflection-based lookup in Unity, we design a safe resolution algorithm, \texttt{\small FindMethodSafely}. To tackle the challenge of locating bindable methods for standard \texttt{\small GetMethod}, \texttt{\small FindMethodSafely} conducts a prioritized multi-level search that first seeks parameter-free methods and gradually broadens the search to the object's parent classes. It enables robust and deterministic binding with warning support. ii) \textit{Serializable Invocation:} Standard UnityEvents are limited to serializing parameterless void methods. To support complex VR interactions requiring return values, \texttt{\small ParameterResolver} dynamically generates a \texttt{\small SerializableMethodWrapper}, which encapsulates method calls with return types, allowing them to be serialized in the Inspector and executed reliably. The FIDR exposes registration APIs to the AU Adapter and search APIs to AAU Manager, while FIDC consumes these mappings for runtime operations. Together, these components ensure consistent resolution between the editor and runtime environments, providing visual debugging support via the Unity Inspector.

\subsection{Runtime Binding and Interaction Plan Execution}
\label{subsec:interaction-plan-execution}

As shown in Fig.~\ref{fig:adaptation_overview}, runtime execution completes the plan-to-interaction mapping in two stages.

\textit{1) AAU Manager} performs two steps. \circled{\footnotesize 3} \textbf{AAU Loading:} Once plan execution starts, the AAU Manager loads the AAUs adapted from the current plan. \circled{\scriptsize 4.1} \textbf{AAU Binding} and \circled{\scriptsize 4.2} \textbf{ID Searching:} The AAU Manager parses the loaded AAUs with \textit{dynamic parameters} and attaches Action script instances to the corresponding objects under test. These attached scripts also act as tags to differentiate interactable objects from others. Then, AAU Manager resolves the public fields of these script instances (e.g., GO references, lists of \texttt{\small methodCallUnit}), matches each FileID to the corresponding object via the ID Manager APIs, and assigns the resolved objects to the fields.

\textit{2)} \AgentName serves as the runtime execution engine that loads adapted AAUs and executes concrete VR interactions. After all static parameters are registered during edit-time and all dynamic references are resolved by the AAU Manager at runtime, \AgentName takes over the final two steps. \circled{\footnotesize 5} \textit{Action Loading:} \AgentName first parses the bound AAUs attached to scene objects and reconstructs the task hierarchy defined in the interaction plan. Specifically, it organizes AAUs into a sequence of \texttt{\small Task Units}, each consisting of multiple executable action instances. During this process, \AgentName extracts all action-specific parameters (e.g., target objects, transformation values, event callbacks) and validates their availability to prepare for execution. \circled{\footnotesize 6} \textit{Action Execution:} Once the execution sequence is constructed, \AgentName interprets each action as a concrete VR interaction to execute. Navigation behaviors, such as moving to an interactable object or aligning viewpoints, are automatically handled by the EAT navigation modules. Interaction behaviors, including object grabbing, triggering, transformation, and event invocation, are executed through corresponding action primitives that directly manipulate Unity objects and components.
\label{subsubsec:VRAgent}

Together, adaptation and execution ground a high-level plan in concrete VR interactions. 
The plan records \textit{what} behavior to exercise and on \textit{which} symbolic objects. \AgentName resolves \textit{how} to realize that intent in the current scene, then coordinates navigation and interaction to exercise the resulting application states.

\section{Implementation and Experiment Settings}
\subsection{Research Questions}
\begin{itemize}[leftmargin=0pt,labelindent=0pt,noitemsep,topsep=0pt] 
\item \textbf{RQ1. TODG Accuracy and Scenario Dependency Coverage:} How accurately does TODG represent artifact-derived relations, and what proportion of the dependencies required by representative interaction scenarios does it capture?
\item \textbf{RQ2. Interaction Plan Quality and Execution:} How well do the generated interaction plans cover test targets and required interactions, and how reliably are their actions resolved and executed?
\item \textbf{RQ3. Automated VR Testing Effectiveness:} How effectively and efficiently does \AgentName exercise VR application logic and expose failures compared with existing VR testing approaches?
\item \textbf{RQ4. Dependency-Guided Interaction Plan Generation:} How do TODG context and action constraints affect interaction-plan quality and the behavior exercised during execution?
\item \textbf{RQ5. Executable Interaction Support:} How do individual interaction types contribute to the behavior exercised by interaction plans?
\end{itemize}

\subsection{Evaluation Metrics}
\textit{(1) Interaction Plan Quality and Resolvability:} We first assess whether a generated plan satisfies the action contract and refers to application elements that the adaptation pipeline can resolve. Table~\ref{tab:err} defines error categories. \textbf{Correctness} ($\mathrm{CER@100AU}$) counts schema violations per 100 actions. \textbf{Consistency} ($\mathrm{CVR@100AU}$) counts incompatible object, action, parameter, and identifier references. In addition, \textbf{Duplication} ($\mathrm{DR@100AU}$) measures redundant actions, while \textbf{Coverage of Interactable GOs} ($\mathrm{CoIGO}$) reports the proportion of TODG-derived test targets included in a plan.

\begin{table}[!hbp]
\caption{Error categories for evaluation of generated interaction plans.}
\centering
\label{tab:err}
\small
\setlength{\tabcolsep}{4pt}
\renewcommand{\arraystretch}{1.10}
\begin{tabularx}{\linewidth}{@{}l l >{\raggedright\arraybackslash}X@{}}
\toprule
\textbf{Aspect} & \textbf{Error Type} & \textbf{Definition} \\
\midrule
\textbf{Correctness} 
  & Invalid\_Method\_Parameters (IMP) & Not Supported Method parameters. \\
  & Schema\_Error (SE) & Violate the expected JSON schema.  \\
  & Unknown\_Action\_Type (UAT) &  Unsupported Action type. \\
\midrule
\textbf{Consistency} 
  & Action\_on\_Forbidden\_GOs (AFG) & Actions performed on prohibited GOs.  \\
  & Missing\_Component (MC) & Actions performed on GOs without required components.  \\
  & Script\_Not\_Found (SNF) & Not found required testing script.  \\
  & Invalid\_Script\_Inheritance (ISI) & Incorrect inheritance among scripts.  \\
  & Invalid\_Method\_Signature (IMS) &Unexpected Method signatures.  \\
  & GOs\_Name\_Mismatch (GNM) & Inconsistent names for GOs.  \\
   & Prefab\_Mismatch (PM) &  Prefab fileID differs from predefined values.  \\
\bottomrule
\end{tabularx}
\end{table}

\textit{(2) Interaction Plan Execution and Testing Outcomes:}
We measure execution reliability and the application behavior exercised by the adapted plans. \textbf{Line Coverage} ($LC$) is the percentage of executable lines reached, and \textbf{Method Coverage} ($MC$) is the percentage of methods invoked. We also report planned-action completion, dispatched-action success, end-to-end preparation time, and failures exposed during execution.

\subsection{Baselines and Datasets}

We compare \AgentName with SOTA testers for VR apps, including \textit{VRGuide} and \textit{VRExplorer}. Our evaluation is conducted on two groups of VR projects, as summarized in Table~\ref{tab:vr_projects}. G1 contains nine projects adopted from the baseline's experimental dataset. G2 includes four newly collected open-source VR projects. For these additional projects, we configure and run the baseline methods for comparison. 

\begin{table}[!hbp]
\centering
  \caption{Metrics of Datasets}
  \label{tab:vr_projects}
  \small
\setlength{\tabcolsep}{7pt}
\renewcommand{\arraystretch}{1.10}
\begin{tabular}{@{}llrrrrr@{}}
    \toprule
    & 
    \textbf{Projects} & 
    \textbf{Scripts} & 
    \textbf{LOC} & 
    \textbf{Files} & 
    \textbf{Scenes} & 
    \textbf{GOs}  \\
    \midrule
    \multirow{9}{*}{\rotatebox[origin=c]{90}{G1}}
    & \texttt{\small maze} & 158 & 25,261 & 212 & 1 & 278  \\
    & \texttt{\small UnityCityView} & 182 & 28,335 & 446 & 34 & 1,194 \\
    & \texttt{\small UnityVR} & 150 & 24,858 & 330 & 3 & 124  \\
    & \texttt{\small escapeVr} & 33 & 3,281 & 375 & 6 & 1,095 \\
    & \texttt{\small EE-Room} & 88 & 4,450 & 1,063 & 8 & 1,517\\
    & \texttt{\small VGuns} & 81 & 10,900 & 848 & 36 & 1,653  \\
    & \texttt{\small VR-Room} & 65 & 3,660 & 679 & 2 & 414  \\
    & \texttt{\small Parkinson-VR} & 275 & 38,437 & 968 & 33 & 1,566 \\
    & \texttt{\small VR-Basics} & 62 & 2,677 & 724 & 5 & 2,143  \\

    \cmidrule(l){1-7}
    \multirow{4}{*}{\rotatebox[origin=c]{90}{G2}}
    & \texttt{\small vr-firefighter} & 88 & 8,437 & 700 & 2 & 1,397 \\
     & \texttt{\small EscapeTheRoomVR} & 183 & 22,685 & 2023 & 8 & 901 \\
    & \texttt{\small wheelchair-sim} & 26 & 989 & 238 & 7 & 2,014 \\
    & \texttt{\small BowlingVR} & 25 & 2,530 & 391 & 4 & 1,417 \\
    \bottomrule
  \end{tabular}

\end{table}

\subsection{Experiment Settings}
\textbf{Implementation Details.} We implement dependency-guided interaction plan generation in Python. Cross-Object Interaction Modeling uses rule-based SATs to infer COI edges between GOs. Four LLMs serve as planner implementations through their official APIs with a fixed sampling temperature of 0. We use a conversation length of 6, chosen after five pilot runs to balance plan quality and context length. We also log token usage and API fees; the total cost per project ranges from about \$0.120 to \$0.620. The execution pipeline is implemented in Unity using C\# \texttt{\small MonoBehaviour}-based components that adapt interaction plans, bind runtime objects, and invoke interaction primitives. For baselines, we use reported metrics when available and open-source implementations. All experiments run on a Windows~11 workstation with an Intel Core i5-14600KF, NVIDIA RTX 5060 Ti, 32GB RAM, and 1TB storage, using the same Unity version as the evaluated projects.

\textbf{Ablation Study.}
We conduct ablation studies on prompt design (RQ4) and interaction actions (RQ5). 
For RQ4, we remove AU Guidelines and DP, and construct a variant without TODG context that only retains explicit component references. 
For RQ5, we disable individual action types by removing their definitions from the action JSON schema.

\subsection{Reference-Scenario Evaluation}
\label{subsec:interaction_scenario_study}

We evaluate representative interaction scenarios from
\texttt{\small escapeVr} and \texttt{\small VR-Room}. Each
scenario contains causally related interactions or events and a verifiable
postcondition. Table~\ref{tab:reference-scenarios} summarizes each required
interaction sequence and its formal postconditions.
Interaction plans specify the interactions to execute, while independently constructed
reference scenarios supply expected behavior and postconditions for evaluating
the resulting application behavior.

\textbf{Reference Scenarios.}
An evaluation-only artifact analyzer identifies candidate
interactions and events in Unity scenes, prefabs, and C\# scripts. Two
evaluators, without access to TODG or generated plans, independently validate
and organize these candidates using project artifacts, documentation, and
exploratory executions. Before reconciliation, they achieve strong inter-rater
agreement (Cohen's $\kappa=0.86$). They resolve disagreements and freeze the
reference scenarios and matching rules before comparison. For runtime evaluation, a lightweight Unity
tracer records runtime traces of executed actions, callbacks, state transitions, and
postconditions.

\textbf{Coverage Metrics.}
Each validated reference scenario specifies the interactions, causal dependencies, runtime events, and postconditions required for completion. These predefined criteria provide the denominators for the coverage metrics.
\textit{TODG Dependency Coverage}, \textit{Plan Interaction Coverage}, and \textit{Runtime Event Coverage} measure the
proportions of required dependencies represented, interactions planned, and
events observed, respectively. \textit{Scenario Completion Rate} is the
proportion of scenarios for which all required interactions and events occur, and
the postcondition holds. We report the underlying counts and project-level rates.

\begin{table}[!htbp]
\centering
\caption{Reference interaction scenarios used in the coverage study.}
\label{tab:reference-scenarios}
\renewcommand{\arraystretch}{1.05}
\small
\setlength{\tabcolsep}{4pt}
\renewcommand{\arraystretch}{1.15}
\begin{tabularx}{\linewidth}{@{}l >{\raggedright\arraybackslash}p{.18\linewidth} >{\raggedright\arraybackslash}p{.25\linewidth} >{\raggedright\arraybackslash}X@{}}
\toprule
\textbf{Project} & \textbf{Scenario} & \textbf{Required interactions (\(A\))} &
\textbf{Postconditions (\(Q\))} \\
\midrule
\texttt{\small escapeVr}
& \(W_1\): Room 1 & Grab and place the cube &
  \(\mathit{snapped}(k)\land\allowbreak{}\neg\mathit{active}(c)\land\allowbreak{}\neg\mathit{openTrigger}\) \\
& \(W_2\): Room 2 & Place the three puzzle objects &
  \(S\land\allowbreak{} C\land\allowbreak{} P\land\allowbreak{}\mathit{snapped}(s,c,p)\land\allowbreak{}\mathit{doorOpen}\) \\
& \(W_3\): Room 3 & Block both connected light beams &
  \(l_1\land\allowbreak{} l_2\land\allowbreak{}\neg\mathit{conn}(L_1,L_2)\land\allowbreak{}\mathit{doorOpen}\land\allowbreak{}\mathit{audio}\) \\
\midrule
\texttt{\small VR-Room}
& \(W_1\): Start room & Activate the scene-transition control &
  \(\mathit{activeScene}=R'\land\allowbreak{}\mathit{activeScene}\neq R\) \\
& \(W_2\): Fire projectile & Activate the selected launcher &
  \(\mathit{exists}(p')\land\allowbreak{}\mathit{movingAway}(p',g)\land\allowbreak{}\mathit{playing}(a)\) \\
& \(W_3\): Media controls & Press the play and stop controls &
  \(\mathit{state}(m)=\mathit{lastRequestedState}\land\allowbreak{}\neg\mathit{spuriousRestart}(m)\) \\
& \(W_4\): Room effects & Activate the room-effect control &
  \(\mathit{state}(x)=\mathit{requestedState}\land\allowbreak{}\mathit{target}=x\land\allowbreak{}\mathit{persistent}(x)\) \\
& \(W_5\): Rotate cover & Activate the cover-rotation control &
  \(\mathit{angle}(v)=\theta_t\land\allowbreak{}\neg\mathit{stalled}(v)\land\allowbreak{}\neg\mathit{reversed}(v)\) \\
\bottomrule
\end{tabularx}
\end{table}

\section{Results and Analysis}
\subsection{RQ1: TODG Accuracy and Scenario Dependency Coverage}
We construct TODGs from the JSON facts extracted from each VR project's source code and scene artifacts. We then retain target GOs and their relevant relations to form the test-relevant TODG subgraph used for interaction plan generation. Table~\ref{tab:statis} reports the statistics of the original TODGs and their test-relevant subgraphs. The subgraphs substantially reduce graph size while largely preserving relational expressiveness. On average, node and edge counts drop by 50.7\% and 44.6\%, with medians of 44.6\% (nodes) and 33.3\% (edges), respectively. All 13 subgraphs retain the COI edges. These results show that the selection procedure focuses plan generation on test-relevant interactions. Notably, \texttt{\small EE-Room} and \texttt{\small escapeVr} contain more COI edges between GOs, indicating more complex, multi-step behavior.

\begin{table}[htbp]
\caption{Statistics of Extracted/Original TODGs of 13 Projects.}

\label{tab:statis}
\centering
\small
\setlength{\tabcolsep}{4pt}
\renewcommand{\arraystretch}{1.10}
\begin{tabular}{@{}lrrrr@{}}
\toprule
\multirow{2}{*}{\textbf{Projects}}  &
    \multicolumn{4}{c}{\textbf{Extracted TODG} / \textbf{Original TODG}} \\ \cmidrule(l){2-5}
       & \textbf{\# of Nodes}  & \textbf{\# of Edges}  & \shortstack{\textbf{\# of Edge}\\\textbf{Types}}
       & \shortstack{\textbf{\# COI}\\\textbf{Edges}}
       \\ \midrule
      \texttt{maze} & 
      288 / 367 ($\downarrow$21.5\%) & 467 / 524 ($\downarrow$10.9\%) & 
     10 / 10 &
     14 / 14 \\ 
      \texttt{UnityCityView} &
      97 / 120 ($\downarrow$19.2\%) & 122 / 138 ($\downarrow$11.6\%)& 10 / 10 &
     15 / 15
      \\ 
      \texttt{UnityVR} &61 / 99 ($\downarrow$38.4\%) & 56  / 84 ($\downarrow$33.3\%)& 9 / 9  &
       1 / 1\\ 
      \texttt{escapeVr}  &
      109 / 182 ($\downarrow$40.1\%) & 179 / 241 ($\downarrow$25.7\%)& 8 / 8 & 29 / 29 \\
      \texttt{EE-Room}   &1,236 / 1,461 ($\downarrow$15.4\%)& 1609 / \textbf{1,773} ($\downarrow$9.25\%)& 8 / 8 & 
      30 / \textbf{30}\\
      \texttt{VGuns} & 351 / 998 ($\downarrow$64.8\%)& 385 / 760 ($\downarrow$49.3\%)& 10 / 10& 5 / 5\\
      \texttt{VR-Room}  & 145 / 611 ($\downarrow$76.3\%) & 125 / 694 ($\downarrow$82.0\%)& 9  / 9 & 3 / 3\\
      \texttt{Parkinson-VR}  &211 / 654 ($\downarrow$67.7\%) & 264 / 808  ($\downarrow$67.3\%)& 8 / 8 & 16 / 16\\
      \texttt{VR-Basics}   &286 / 799 ($\downarrow$64.2\%) & 324 / 813 ($\downarrow$60.2\%)& 8 / 8
      & 3 / 3\\
      \texttt{vr-firefighter} & 609 / 1,099 ($\downarrow$44.6\%)& 746 / 1,062 ($\downarrow$29.8\%)& 6 / 6 &  0 / 0 \\
      \texttt{EscapeTheRoomVR}  &
       643 / 748 ($\downarrow$14.0\%)&  656 / 728 ($\downarrow$9.89\%)& 8 / 8& 5 / 5\\
      \texttt{wheelchair-sim}& 207 / \textbf{4,097}($\downarrow$95.0\%)& 137  / 1685 ($\downarrow$91.9\%)& 8 / 8 & 10 / 10\\
      \texttt{BowlingVR}  & 19 / 917 (\textbf{$\downarrow$97.9\%})& 23 / 1,175 (\textbf{$\downarrow$98.0\%})& 6 / 7& 0 / 0\\
      \bottomrule
\end{tabular}
\end{table}

To measure the correctness of the constructed TODG, we conduct stratified random sampling of TODG edges across eight projects. We select 40\% of total edges and mirror the original proportion of each edge type. Errors are categorized, and precision (95\% Wilson CIs) and inter-rater agreement (Cohen’s $\kappa$ = 0.840) are reported. The general precision is 93.3\% [89.2\%, 96.2\%], which confirms our TODGs' precision. The extracted TODGs efficiently preserve all test-relevant components while maintaining the original edge types. Manual evaluation confirms correctness. Ablation study in \S~\ref{sec:ablation} will demonstrate TODGs' effectiveness.

Table~\ref{tab:interaction_scenario_coverage} further evaluates TODG against the independently validated reference scenarios described in \S~\ref{subsec:interaction_scenario_study}. TODG represents 15 of the 18 task-critical dependencies in \texttt{\small escapeVr} (83.3\%) and 5 of the 8 dependencies in \texttt{\small VR-Room} (62.5\%). These scenario-level rates show that TODG captures most required dependencies in \texttt{escapeVr} and more than half in \texttt{\small VR-Room}. Nonetheless, some event-level dependencies are not recovered. For instance, the extracted subgraph represents `\texttt{\small LaunchProjectile.Fire}' and `\texttt{\small PlayQuickSound.Play}' as sibling listeners of the same activation event, without inferring a directed causal edge between them. 

\begin{table}[tbp]
\caption{Reference-scenario coverage for interaction plan generation and execution.}
\label{tab:interaction_scenario_coverage}
\centering
\small
\setlength{\tabcolsep}{4pt}
\renewcommand{\arraystretch}{1.10}
\begin{tabular}{@{}lcccccc@{}}
\toprule
\textbf{Projects} & \textbf{Scenarios} & \textbf{Dependencies}
& \shortstack{\textbf{TODG}\\\textbf{dependency}\\\textbf{coverage}}
& \shortstack{\textbf{Plan}\\\textbf{interaction}\\\textbf{coverage}}
& \shortstack{\textbf{Runtime}\\\textbf{event}\\\textbf{coverage}}
& \shortstack{\textbf{Scenario}\\\textbf{completion}\\\textbf{rate}} \\
\midrule
\texttt{\small escapeVr}
& 3 & 18 & 15/18 (83.3\%) & 7/7 (100\%)
& 30/30 (100\%) & 2/3 (66.7\%) \\
\texttt{\small VR-Room}
& 5 & 8 & 5/8 (62.5\%) & 4/6 (66.7\%) & 10/15 (66.7\%) & 3/5 (60.0\%) \\
\bottomrule
\end{tabular}
\end{table}

\answer{1}{TODG provides a compact and accurate representation of test-relevant VR artifacts while preserving cross-object interactions. Its high sampled-edge precision and strong coverage of task-critical dependencies demonstrate its effectiveness in supporting interaction plan generation.}

\subsection{RQ2: Interaction Plan Quality and Execution}
\textit{(1) Plan Quality and Resolution:} We first apply JSON-Schema validation and rule-based checks before binding or execution. The `RQ2' rows of Table~\ref{tab:quality} compare the four planners across syntax errors (CER), consistency violations (CVR), duplicate actions (DR), and interactable-object coverage (CoIGO); the `RQ4' rows report the same measures for the two ablations. All planners produce schema-valid plans ($\mathrm{CER@100AU}=0$), while GPT-5.2 has the fewest consistency violations, followed by Qwen3-Max. Next, each HAU is specialized into a predefined EAT C\# class and checked through identifier resolution. Finally, GPT-5 produces the fewest duplicate actions, while Qwen3-Max and GPT-5 cover the largest proportions of TODG-derived test targets, with no statistically significant difference between them (Wilcoxon signed-rank test, $p>0.05$). Notably, Qwen3-Max often generates null \textit{Trigger} actions
, while the effect is far less common in GPT-5. 

\begin{table}[htbp]
\caption{Quality of generated interaction plans (`$\downarrow$' lower better and `$\uparrow$' higher better).}
\label{tab:quality}
\centering
\small
\setlength{\tabcolsep}{4pt}
\renewcommand{\arraystretch}{1.10}
\begin{tabular}{@{}llcccc@{}}
\toprule
\multicolumn{2}{c}{\textbf{Experiments}}&  \shortstack{\textbf{Correctness}\\(CER $\downarrow$)} & \shortstack{\textbf{Consistency}\\(CVR $\downarrow$)} & \shortstack{\textbf{Duplication}\\(DR $\downarrow$)} &  \shortstack{\textbf{Interactable GOs}\\(CoIGO $\uparrow$)}   \\ \midrule
     \textbf{RQ2}& \textbf{GPT-5} & 0 & 188 ($\pm$88.9) & \textbf{16.1 ($\pm$15.0)} &  88.4 ($\pm$17.4) \\ 
      &\textbf{GPT-5.2} & 0 & \textbf{170 ($\pm$88.5)}   & 19.6 ($\pm$15.4) & 86.2 ($\pm$18.8)   \\ 
      &\textbf{Gemini-3-pro} & 0  & 184 ($\pm$109) & 18.4 ($\pm$14.2) & 86.7 ($\pm$13.1) \\ 
     & \textbf{Qwen3-Max} & 0 & 176 ($\pm$99.7) & 20.1 ($\pm$13.5) & \textbf{90.0 ($\pm$10.9)} \\
      \midrule
      \textbf{RQ4}& \textbf{w/o AU Guidelines \& DP} & 0 & 176 ($\pm$74.3) & 27.8 ($\pm$19.8) & 89.3 ($\pm$17.0)\\ 
      & \textbf{w/o TODG} & 0.0380 ($\pm$0.163) & 195 ($\pm$48.4) & 4.16 ($\pm$4.39) & 33.2($\pm$35.6)  \\ 
      \bottomrule
\end{tabular}
\end{table}

\begin{table}[p]
\caption{Comparison of different planners, baseline methods, and ablation study of \AgentName.
  \textit{LC} and \textit{MC} are reported as percentages.}
\label{tab:llm_ablation_combined}
\centering
\fontsize{8}{9.3}\selectfont
\setlength{\tabcolsep}{2.5pt}
\renewcommand{\arraystretch}{1.02}
\newcommand{\best}[1]{\textbf{{#1}}}
\begin{tabular}{@{}l|lrr|lrr|lrr@{}}
\toprule
\multirow{2}{*}{\textbf{Projects}}
& \multicolumn{3}{c|}{\textbf{RQ2}}
& \multicolumn{3}{c|}{\textbf{RQ3}}
& \multicolumn{3}{c}{\textbf{RQ4}} \\
\cmidrule(lr){2-4} \cmidrule(lr){5-7} \cmidrule(lr){8-10}
& \textbf{Planners} & \textbf{\textit{LC}} & \textbf{\textit{MC}}
& \textbf{Approaches} & \textbf{\textit{LC}} & \textbf{\textit{MC}}
& \textbf{Variants} & \textbf{\textit{LC}} & \textbf{\textit{MC}} \\
\midrule

\multirow{4}{*}{\texttt{maze}}
 & GPT-5    & 84.9 & 85.3
 & VRGuide      & 66.5 & 70.6
 & w/o AU Guidelines \& DP & 49.8 & 50.0 \\
 & GPT-5.2   & 84.9 & 85.3
 & VRExplorer   & 81.7 & 82.4
 & w/o TODG     & 45.0 & 44.1 \\
 & Gemini-3-pro  & \underline{83.7} & \underline{82.4}
 & \AgentName   & \best{84.9} & \best{85.3}
 & \AgentName & \textbf{84.9} & \textbf{85.3} \\
 & Qwen3-Max    & 84.9 & 85.3
 &              &        &
 &              &        &        \\
\midrule

\multirow{4}{*}{\texttt{UnityCityView}}
 & GPT-5    & 93.1 & 100
 & VRGuide      & 67.7 & 78.4
 & w/o AU Guidelines \& DP & 93.1 & 100 \\
 & GPT-5.2   & 93.1 & 100
 & VRExplorer   & 92.2 & \best{100}
 & w/o TODG     & 21.4 & 32.4 \\
 & Gemini-3-pro  & 93.1 & 100
 & \AgentName   & \best{93.1} & \best{100}
 & \AgentName & 93.1 & 100 \\
 & Qwen3-Max    & 93.1 & 100
 &              &        &
 &              &        &        \\
\midrule

\multirow{4}{*}{\texttt{UnityVR}}
 & GPT-5    & 88.9 & 92.3
 & VRGuide      & 64.8 & 84.6
 & w/o AU Guidelines \& DP & 88.9 & 92.3 \\
 & GPT-5.2   & \underline{85.2} & 92.3
 & VRExplorer   & 75.9 & \best{92.3}
 & w/o TODG     & 18.5 & 38.5 \\
 & Gemini-3-pro  & 88.9 & 92.3
 & \AgentName   & \best{88.9} & \best{92.3}
 & \AgentName & 88.9 & 92.3 \\
 & Qwen3-Max    & 88.9 & 92.3
 &              &        &
 &              &        &        \\
\midrule

\multirow{4}{*}{\texttt{escapeVr}}
 & GPT-5    & \textbf{100} & 100
 & VRGuide      & 34.0 & 52.6
 & w/o AU Guidelines \& DP & 61.3 & 73.7 \\
 & GPT-5.2   & 84.9 & 100
 & VRExplorer   & 84.9 & 84.2
 & w/o TODG     & 70.8 & 84.2 \\
 & Gemini-3-pro  & 84.9 & 100
 & \AgentName   & \best{100} & \best{100}
 & \AgentName & \textbf{100} & \textbf{100} \\
 & Qwen3-Max    & \underline{70.8} & \underline{94.7}
 &              &        &
 &              &        &        \\
\midrule

\multirow{4}{*}{\texttt{EE-Room}}
 & GPT-5    & \textbf{62.7} & \textbf{88.2}
 & VRGuide      & 38.1 & 58.1
 & w/o AU Guidelines \& DP & 55.7 & 80.2 \\
 & GPT-5.2   & 53.4 & 76.2
 & VRExplorer   & \best{70.6} & \best{88.2}
 & w/o TODG     & 48.3 & 71.3 \\
 & Gemini-3-pro  & 53.4 & 76.2
 & \AgentName   & 62.7 & \best{88.2}
 & \AgentName & \textbf{62.7} & \textbf{88.2} \\
 & Qwen3-Max    & 54.7 & 77.2
 &              &        &
 &              &        &        \\
\midrule

\multirow{4}{*}{\texttt{VGuns}}
 & GPT-5    & 75.7 & \textbf{72.2}
 & VRGuide      & 28.7 & 38.9
 & w/o AU Guidelines \& DP & 60.3 & 61.1 \\
 & GPT-5.2   & \textbf{77.6} & 69.4
 & VRExplorer   & \best{77.6} & \best{77.8}
 & w/o TODG     & 48.5 & 55.6 \\
 & Gemini-3-pro  & 60.7 & 61.1
 & \AgentName   & 75.7 & 72.2
 & \AgentName & \textbf{75.7} & \textbf{72.2} \\
 & Qwen3-Max    & \underline{60.3} & 61.1
 &              &        &
 &              &        &        \\
\midrule

\multirow{4}{*}{\texttt{VR-Room}}
 & GPT-5    & \textbf{77.9} & \textbf{83.5}
 & VRGuide      & 41.0 & 50.6
 & w/o AU Guidelines \& DP & 65.4 & 73.4 \\
 & GPT-5.2   & 73.3 & 79.8
 & VRExplorer   & 77.6 & \best{83.5}
 & w/o TODG     & 51.7 & 59.5 \\
 & Gemini-3-pro  & 71.0 & \underline{78.5}
 & \AgentName   & \best{77.9} & \best{83.5}
 & \AgentName & \textbf{77.9} & \textbf{83.5} \\
 & Qwen3-Max    & \underline{70.5} & 79.8
 &              &        &
 &              &        &        \\
\midrule

\multirow{4}{*}{\texttt{Parkinson-VR}}
 & GPT-5    & 95.7 & 100
 & VRGuide      & 42.0 & 53.9
 & w/o AU Guidelines \& DP & 95.7 & 100 \\
 & GPT-5.2   & 95.7 & 100
 & VRExplorer   & \best{95.7} & \best{100}
 & w/o TODG     & 72.5 & 76.9 \\
 & Gemini-3-pro  & 95.7 & 100
 & \AgentName   & \best{95.7} & \best{100}
 & \AgentName & 95.7 & 100 \\
 & Qwen3-Max    & 95.7 & 100
 &              &        &
 &              &        &        \\
\midrule

\multirow{4}{*}{\texttt{VR-Basics}}
 & GPT-5    & 82.4 & 92.1
 & VRGuide      & 41.0 & 50.6
 & w/o AU Guidelines \& DP & 82.4 & 92.1 \\
 & GPT-5.2   & 82.4 & 92.1
 & VRExplorer   & 79.0 & 84.9
 & w/o TODG     & 68.9 & 77.8 \\
 & Gemini-3-pro  & 82.4 & 92.1
 & \AgentName   & \best{82.4} & \best{92.1}
 & \AgentName & 82.4 & 92.1 \\
 & Qwen3-Max    & \underline{81.9} & 92.1
 &              &        &
 &              &        &        \\
\midrule

\multirow{4}{*}{\texttt{vr-firefighter}}
 & GPT-5    & \textbf{92.1} & \textbf{100}
 & VRGuide      & 66.5 & 73.4
 & w/o AU Guidelines \& DP & 80.1 & 89.1 \\
 & GPT-5.2   & 80.7 & 90.6
 & VRExplorer   & 84.8 & 92.6
 & w/o TODG     & 80.1 & 89.1 \\
 & Gemini-3-pro  & 80.7 & 90.6
 & \AgentName   & \best{92.1} & \best{100}
 & \AgentName & \textbf{92.1} & \textbf{100} \\
 & Qwen3-Max    & 80.7 & 90.6
 &              &        &
 &              &        &        \\
\midrule

\multirow{4}{*}{\texttt{EscapeTheRoomVR}}
 & GPT-5    & 72.5 & 90.6
 & VRGuide      & 43.1 & 62.3
 & w/o AU Guidelines \& DP & 73.1 & 90.6 \\
 & GPT-5.2   & \textbf{73.1} & 90.6
 & VRExplorer   & 63.6 & 84.9
 & w/o TODG     & 72.5 & 90.6 \\
 & Gemini-3-pro  & 71.1 & 90.6
 & \AgentName   & \best{72.5} & \best{90.6}
 & \AgentName & 72.5 & 90.6 \\
 & Qwen3-Max    & 71.1 & 90.6
 &              &        &
 &              &        &        \\
\midrule

\multirow{4}{*}{\texttt{wheelchair-sim}}
 & GPT-5    & 53.2 & 81.3
 & VRGuide      & 31.7 & 43.8
 & w/o AU Guidelines \& DP & 53.2 & 81.3 \\
 & GPT-5.2   & 53.2 & 81.3
 & VRExplorer   & 39.2 & 56.3
 & w/o TODG     & 39.2 & 56.3 \\
 & Gemini-3-pro  & 53.2 & 81.3
 & \AgentName   & \best{53.2} & \best{81.3}
 & \AgentName & 53.2 & 81.3 \\
 & Qwen3-Max    & 53.2 & 81.3
 &              &        &
 &              &        &        \\
\midrule

\multirow{4}{*}{\texttt{BowlingVR}}
 & GPT-5    & 61.7 & 90.0
 & VRGuide      & 48.9 & 70.0
 & w/o AU Guidelines \& DP & 61.7 & 90.0 \\
 & GPT-5.2   & 61.7 & 90.0
 & VRExplorer   & 48.9 & 70.0
 & w/o TODG     & 48.9 & 70.0 \\
 & Gemini-3-pro  & 61.7 & 90.0
 & \AgentName   & \best{61.7} & \best{90.0}
 & \AgentName & 61.7 & 90.0 \\
 & Qwen3-Max    & 61.7 & 90.0
 &              &        &
 &              &        &        \\
\bottomrule
\end{tabular}
\end{table}

\textit{(2) Interaction Plan Execution:}
We then execute plans produced by the four planner implementations and measure the application code they exercise. The column `RQ2' of Table~\ref{tab:llm_ablation_combined} shows their $LC$ and $MC$ results across all 13 projects. GPT-5 achieves the highest $LC$ and $MC$ on five projects and the highest averages overall, whereas Qwen3-Max has the lowest averages. The planners exhibit smaller differences on the remaining projects. GPT-5 performs particularly well on projects with more GOs and complex interactions, including \texttt{\small escapeVr}, where both $LC$ and $MC$ reach 100\%. The `RQ2' rows of Table~\ref{tab:average_coverage} summarize these results. For the focused runtime study, we select GPT-5.2 because it has the fewest consistency violations while retaining competitive coverage. Across projects with compatible plan and runtime records, 556 of 676 planned actions complete, yielding an end-to-end planned-action completion rate of 82.3\%. Among the 564 actions that pass validation, resolution, and binding and are dispatched, 556 are successfully executed, yielding a post-dispatch completion rate of 98.6\%. Most failures occur before dispatch or involve \textit{Grab} actions with unreachable destinations.

\textit{(3) Reference-Scenario Coverage:}
As shown in Table~\ref{tab:interaction_scenario_coverage}, the generated interaction plans cover all 7 required interactions in \texttt{escapeVr} and 4 of 6 in \texttt{VR-Room}, corresponding to \textit{Plan Interaction Coverage} values of 100\% and 66.7\%, respectively. During execution, the plans exercise all 30 required runtime events in \texttt{escapeVr} and 10 of 15 in \texttt{VR-Room}. Semantic completion additionally requires the specified postcondition: 2 of 3 \texttt{escapeVr} scenarios and 3 of 5 \texttt{VR-Room} scenarios complete, yielding \textit{Scenario Completion Rate} values of 66.7\% and 60.0\%.

\answer{2}{All four planners generate schema-valid interaction plans and achieve consistently high code coverage, with GPT-5 attaining the highest average coverage. In the focused runtime study, 82.3\% of planned actions complete end to end and 98.6\% of dispatched actions execute successfully. The reference scenarios further show that the plans cover the required interactions and events and achieve meaningful semantic outcomes.  }

\subsection{RQ3: Automated VR Testing Effectiveness}
\textit{(1) Code Coverage:} To evaluate the overall effectiveness of \AgentName, we use GPT-5 consistently across all projects because it achieves the highest average coverage in RQ2, and compare this fixed configuration with two SOTA methods. The column `RQ3' of Table~\ref{tab:llm_ablation_combined} reports $LC$ and $MC$ results. Overall, \AgentName outperforms both methods in average $LC$ and $MC$. Specifically, \AgentName matches or exceeds the best baseline in $LC$ for 12 out of 13 projects and in $MC$ for 12 projects; the exceptions are \texttt{\small EE-Room} for $LC$ and \texttt{\small VGuns} for $MC$. In interaction-dense environments, \AgentName reaches complete coverage on \texttt{\small escapeVr} and remains competitive on projects such as \texttt{\small VR-Room} and \texttt{\small EE-Room}, where long-horizon trigger sequences are harder for automated testers.

Dependency-guided interaction plan generation enables \AgentName to exercise interaction paths that reach more application logic. \textit{VRGuide} uses a simpler scene-navigation strategy, while \textit{VRExplorer} relies on manually constructed EAT configurations that must be created for each new project. \AgentName achieves 100\% $MC$ in \texttt{\small UnityCityView}, \texttt{\small escapeVr}, and \texttt{\small Parkinson-VR} under the study configuration.

\textit{(2) Testing Efficiency:} 
We evaluate end-to-end testing workflow efficiency, where the primary cost comes from manual configuration rather than runtime execution. \AgentName's automated workflow takes about 8 minutes per project on average, including TODG construction (about 2 minutes), interaction plan generation (about 3--5 minutes), and execution-pipeline configuration (about 2 minutes). Even for the largest project, \texttt{\small EE-Room}, the total time is about 10 minutes. In contrast, \textit{VRExplorer} requires expensive manual setup
, typically taking \DIFdelbegin \DIFdel{30–90 }\DIFdelend \DIFaddbegin \DIFadd{30--90 }\DIFaddend minutes (depending on project complexity). Overall, \AgentName \DIFdelbegin \DIFdel{significantly }\DIFdelend \DIFaddbegin \DIFadd{substantially }\DIFaddend reduces human workload \DIFdelbegin \DIFdel{by eliminating the dominant source of }\DIFdelend \DIFaddbegin \DIFadd{while retaining }\DIFaddend \DIFdelbegin \DIFdel{testing cost in VR apps}\DIFdelend \DIFaddbegin \DIFadd{automation and high coverage}\DIFaddend .

\textit{(3) Bug Detection:}
To assess \AgentName's practical utility, we examine its ability to expose real-world failures. Across four VR projects, \AgentName reproduces all previously reported bugs included in our evaluation and exposes two additional defects not observed in the baseline executions. The first is a \texttt{\small NullReferenceException} crash in \texttt{\small VR-Basics}, caused by dereferencing a null \texttt{\small Renderer}. The second occurs in \texttt{\small escapeVr}, where a non-terminating animation repeatedly opens a door, causing continued resource consumption and severe visual corruption; we classify this defect as uncontrolled resource consumption (CWE-400)~\cite{CWE_400}. We validate each defect from a clean state using a fixed interaction sequence and an explicit oracle including the exception trace or persistent non-termination and visual corruption. Then, we reproduce it in five independent executions. In total, \AgentName exposes four functional bugs and one non-functional bug.

 \DIFdelbegin 
\DIFdelend \DIFaddbegin 
\answer{3}{\AgentName consistently achieves higher average code coverage than both baselines while substantially reducing project-specific setup effort. It also exposes all evaluated real-world failures and identifies two failures missed by the baselines.}
\DIFaddend

\subsection{RQ4: Dependency-Guided Interaction Plan Generation}
\label{sec:ablation}
To assess the contribution of dependency guidance and action constraints for interaction plan generation, we evaluate three variants using GPT-5: (1) full guidance; (2) without (w/o) AU Guidelines \& DP; and (3) w/o TODG context.
The RQ4 rows of Table~\ref{tab:average_coverage} demonstrate that removing AU Guidelines \& DP reduces average $LC$ by 11.5\% and average $MC$ by 8.66\%. Specifically,
both $LC$ and $MC$ decrease markedly in interaction-intensive VR projects such as \texttt{\small maze}, \texttt{\small VR-Room}, and \texttt{\small VGuns}, indicated by the column `RQ4' of Table~\ref{tab:llm_ablation_combined}. As for IP quality, $\mathrm{DR@100AU}$ increases by 73.2\%\DIFdelbegin \DIFdel{as illustrated by  }\DIFdelend \DIFaddbegin \DIFadd{, as shown in }\DIFaddend the `RQ4' column of Table~\ref{tab:quality}. 
Overall, our guidelines for action-type and redundancy instructions are essential for generating \DIFdelbegin \DIFdel{valid and consistent }\DIFdelend \DIFaddbegin \DIFadd{useful }\DIFaddend action units.

\begin{table}[tbp]
\caption{Statistics of $LC$ and $MC$ across evaluated projects.}
\centering
\small
\setlength{\tabcolsep}{6pt}
\renewcommand{\arraystretch}{1.1}
\begin{tabular}{@{}llrrrr@{}}
\toprule
\textbf{RQ} & \textbf{Setting} & \textbf{\textit{LC} Avg.} & \textbf{\textit{MC} Avg.} & \textbf{\textit{LC} Std.} & \textbf{\textit{MC} Std.} \\
\midrule
\multirow{4}{*}{\textbf{RQ2}}
& GPT-5 & \textbf{80.1} & \textbf{90.4} & 13.9 & 8.17 \\
& GPT-5.2 & 76.9 & 88.3 & 13.1 & 9.15 \\
& Gemini-3-pro & 75.4 & 87.3 & 14.0 & 10.8 \\
& Qwen3-Max & \underline{74.4} & \underline{87.3} & 13.7 & 10.2 \\
\midrule
\multirow{3}{*}{\textbf{RQ3}}
& \textit{VRGuide} & \underline{47.2} & \underline{60.6} & 13.7 & 13.4 \\
& \textit{VRExplorer} & 74.9 & 84.4 & 15.5 & 11.4 \\
& \AgentName (GPT-5) & \textbf{80.1} & \textbf{90.4} & 13.9 & 8.17 \\
\midrule
\multirow{3}{*}{\textbf{RQ4}}
& \AgentName (GPT-5) & \textbf{80.1} & \textbf{90.4} & 13.9 & 8.17 \\
& w/o AU Guidelines \& DP & 70.8 & 82.6 & 15.1 & 14.3 \\
& w/o TODG & \underline{52.8} & \underline{65.1} & 18.7 & 18.3 \\
\bottomrule
\end{tabular}
\label{tab:average_coverage}

\end{table}

Notably, the consequences of removing TODG are even more significant. In terms of test coverage, the w/o TODG variant yields the lowest coverage among all prompt configurations according to Table~\ref{tab:average_coverage}. Across all projects, severe degradations have been observed in projects such as \texttt{\small UnityVR} (decreased by 79.2\%) and \texttt{\small maze} (decreased by 47.0\%). Further, the column `RQ4' of Table~\ref{tab:quality} shows that $\mathrm{CoIGO}$ sharply decreased by 62.5\%. 
These results indicate that TODG supplies scene and program context that the planner cannot recover from component references alone. Together, TODG context and action constraints improve both target coverage and the code coverage achieved by the resulting plans. 

\answer{4}{
TODG guidance and action constraints make complementary contributions to interaction plan generation. TODG is essential for target and code coverage, while action constraints improve coverage and reduce redundant actions.
}

\subsection{RQ5: Executable Interaction Support}
To investigate the impact of different interaction types on \AgentName, we conduct ablation experiments on \texttt{\small escapeVr} by individually removing each action type. We select \textit{Grab} and \textit{Trigger} because together they constitute 83.6\% of all generated Action Units across projects and represent complementary VR behaviors: object manipulation and event activation. Each type is disabled by removing the corresponding JSON actions from the generated interaction plans while retaining all other actions. 
In our experiment, removing \textit{Grab} action causes a significant performance degradation, with $LC$ and $MC$ dropping to 64.2\% and 79.0\%, respectively. Removing \textit{Trigger} action also impairs performance, resulting in $LC$ of 91.5\% and $MC$ of 94.7\%. In contrast, the complete \AgentName achieves 100\% on both metrics. 
 The results indicate that both actions are essential for \DIFdelbegin \DIFdel{performance}\DIFdelend \DIFaddbegin \DIFadd{testing effectiveness}\DIFaddend .

\answer{5}{Both \textit{Grab} and \textit{Trigger} help interaction plans reach application behavior that other actions cannot exercise alone. In \texttt{escapeVr}, \textit{Grab} makes the larger contribution to code coverage.}

\section{Discussion}

\textbf{Threats to Validity.} To assess the quality of interaction plan evaluation, two \DIFdelbegin \DIFdel{experienced }\DIFdelend \DIFaddbegin \DIFadd{senior, non-author }\DIFaddend VR developers independently review 453 randomly sampled errors from 4,\DIFdelbegin \DIFdel{538. }\DIFdelend \DIFaddbegin \DIFadd{538 errors identified by SATs while blinded to the source. }\DIFaddend They achieve strong inter-rater agreement (Cohen’s $\kappa = 0.900$) and identify 58 false positives, resulting in an overall precision of 87.2\%. 
To account for the stochastic nature of LLM and non-determinism in Unity, we assess the stability of our coverage measurements. We perform multiple independent runs for each project and observe LLMs 
\DIFaddbegin \DIFadd{identical coverage in 12 of 13 projects; only }\texttt{\small \DIFadd{VGuns}} \DIFadd{exhibit deviation of less than }\DIFaddend 5\%. 
Therefore, we report the \DIFdelbegin \DIFdel{highest observed coverage values, which reasonably reflect the attainable performance of each method under realistic execution conditions. }\DIFdelend \DIFaddbegin \DIFadd{mean coverage values with standard deviations.
}\DIFaddend TODG derives test-relevant scene and program knowledge from project artifacts, so dependencies revealed exclusively at runtime may remain uncovered. The focused study in \S~\ref{subsec:interaction_scenario_study} quantifies this effect for manually verified reference scenarios selected and validated against project artifacts and runtime behavior. Accordingly, the reported scenario rates characterize the evaluated scenarios in two applications. The current implementation targets Unity/C\# and evaluates semantic completion through scenario-specific postconditions. Future work can incorporate dynamic and visual evidence, support additional engines, and broaden automated functional oracles.

\section{Related Work}
\label{sec:Related Work}

\textbf{XR Application Testing.} 
Prior research investigates automated testing for VR and AR apps. Early tools such as \textit{VRTest}~\cite{VRTest} control the user's camera to explore scenes and interact with objects via random (\textit{VRMonkey}) or greedy (\textit{VRGreed}) strategies. \textit{VRGuide}~\cite{VRGuide} improves coverage by optimizing camera paths using Cut Extension and other techniques. AR-focused approaches like \textsc{PredART}~\cite{PredART}, and VOPA~\cite{VOPA_Towards_Automatic_Oracle_Prediction_for_AR_Testing:_Assessing_Virtual_Object_Placement_Quality_under_Real-World_Scenes} predict object placements or usability patterns to serve as test oracles. Recent model-based tools, e.g., \textit{XRintTest}~\cite{XRintTest} and \textit{VRExplorer}~\cite{zhu_vrexplorer_ase25} 
leverage \DIFdelbegin \DIFdel{s}\DIFdelend  interaction graphs and probabilistic state machines to explore VR scenes.

\textbf{LLMs in VR Software Development.} 
As advanced AI models trained on massive datasets, LLMs can understand and generate text or code. LLMs excel at tasks such as question answering~\cite{li2024flexkbqa, zhuang2023toolqa}, text summarization~\cite{celikten2025benchmarking,zhang2025systematic}, structured output generation~\cite{liu2024llms, liu2024we}, reasoning~\cite{ferrag2025llm, zhang2025ratt}, and conversational engagement~\cite{abbasiantaeb2024let,joko2024doing,duan2025guidellm}. Notable examples include the GPT series~\cite{achiam2023gpt}, Llama~\cite{touvron2023llama}, Gemini~\cite{team2023gemini} and Qwen~\cite{bai2023qwen}. As for software development, LLMs excel at code generation~\cite{wang2023review},  debugging~\cite{tian2024debugbench}, test case generation~\cite{chen2024chatunitest} and agentic systems~\cite{he2025llm} for traditional software. However, their integration with VR software development remains underexplored. Zhu et al.~\cite{zhu2025agentar} propose LLM-based agents that create AR apps via dialogue. Researchers also embed LLM agents to enhance VR user experience. Kadir et al.~\cite{buldu2025cuify} implemented an open-source Unity package to enable speech-based NPC-user interaction with SOTA LLMs. Chen et al. introduce a framework to create VR contexts using JSON data generated by LLMs~\cite{chen2025llmer}. As for testing, Wu et al.~\cite{inproceedings} introduce \textit{XRFix} to automatically identify and fix performance bugs using LLMs in XR apps. Qi et al.~\cite{qi2026harnessing} conduct a case study on using LLMs to identify interactable objects in VR scenes and report limited effectiveness.

\section{Conclusions}

We present \AgentName, an automated framework for dependency-guided interaction plan generation and execution in VR testing. \AgentName constructs TODGs from Unity artifacts to connect test-relevant entities, program facts, and cross-object dependencies. Guided by this graph and a predefined action library, an LLM-based planner generates hierarchical interaction plans. The HAU--AAU pipeline then resolves symbolic references, binds Unity objects, and performs VR interactions.

Evaluation across 13 open-source VR projects shows that \AgentName generates effective interaction plans, grounds them reliably, and exercises more application logic than the evaluated baselines. Specifically, it achieves the highest average code coverage, including 90.4\% method coverage with GPT-5. At runtime, 82.3\% of planned actions complete end to end. Beyond these aggregate metrics, independent reference scenarios show that the plans capture required dependencies, reach relevant runtime events, and complete meaningful VR behaviors. Furthermore, the ablation studies confirm the distinct contributions of TODG guidance, action constraints, and executable interaction types. Finally, \AgentName exposes five real-world failures, including two missed by both baselines. Overall, these results establish dependency-guided plan generation and grounded execution as an effective approach to VR automated testing.

\section{Data Availability}

We release relevant materials at \url{https://github.com/HenryLab-XR/VRAgent}.

\bibliographystyle{IEEEtran}
{\small
\bibliography{reference}
}

\end{document}